\documentclass[10pt, letterpaper]{article}

\usepackage{float}

\usepackage{mathptmx}                 % Sets the font to Times New Roman
\usepackage[margin=1in]{geometry}     % Sets 1-inch margins (standard)
\usepackage{authblk}                  % REQUIRED to use \affil and \author[...]

\usepackage{microtype}

\usepackage{amsmath, amssymb, amsfonts}
\usepackage{xcolor} 
\definecolor{color2}{RGB}{255,255,255} 

\usepackage{graphicx}
\usepackage{subcaption}

\usepackage[hidelinks]{hyperref}
\usepackage[nameinlink]{cleveref}

\providecommand{\keywords}[1]{\textbf{\textit{Keywords---}} #1}

\title{Autoencoders Unlock Hidden Thermodynamic Structure from Nanodiffraction Images of Amorphous Metals}

\author[1]{Rahul Meena}
\author[1]{Wenjiang Huang} 
\author[1]{Spencer Fajardo}
\author[2]{Po-Cheng Kung}
\author[3]{Abner Peralta}
\author[3]{Suzanne LoTiempo}
\author[3]{Katharine Flores}
\author[2]{Paul M. Voyles}
\author[1]{Michael L. Falk}
\author[1]{Michael D. Shields\thanks{Corresponding author:
michael.shields@jhu.edu}}

\affil[1]{Johns Hopkins University, Baltimore, MD, USA}
\affil[2]{University of Wisconsin -- Madison, Madison, WI, USA}
\affil[3]{Washington University in St.\ Louis, St. Louis, MO, USA}
\date{}

\begin{document}

\maketitle
\begin{abstract}

Characterizing the structure of metallic glasses is essential to understanding their synthesis and properties. Electron nanodiffraction patterns encode information about that structure, but connecting the data to structure and properties is challenging. We have developed a variational autoencoder (VAE) trained on simulated nanodiffraction patterns from molecular dynamics (MD) models of Cu-Zr metallic glass quenched at different rates. The VAE condenses nanodiffraction images into a low-dimensional latent space which, despite the compact representation, preserves salient features such as diffraction ring intensities and anisotropies. Reconstruction quality from the simulation-trained VAE is similar for both simulated data and for experimental nanodiffraction from Cu$_{65}$Zr$_{35}$ metallic glass not used in training. Simulated nanodiffraction patterns cluster in the latent space according to their potential energy, which varies by cooling rate. Data from cooling rates not used in training follow the same trend as the data used for training. A linear regression model reliably predicts the potential energy of a structure directly from the VAE latent representation of the nanodiffraction data. Other structural measures, including the total structure factor, the fluctuation microscopy variance, and angular symmetries in nanodiffraction do not have the same predictive power for the potential energy. Thus, for simulated glasses, the VAE represents a method to determine a quantity of physical interest (potential energy) directly from structure characterization data (nanodiffraction) in a way that is not otherwise possible with conventional methods and without an intermediate analysis step.  

\end{abstract}

\vspace{0.5em}

% ============================================================
\section{Introduction}

Glasses, including metallic glasses, lack long-range order, but they exhibit significant short- and medium-range order \cite{Mason1960,Sheng2006,Ma2009,Hirata2011,Cheng2011}. Much of the experimental understanding of these alloys comes from wide-angle diffraction, which is essential to understanding short-range order. Atomistic simulations, especially molecular dynamics (MD), validated against diffraction, fill in information that is not experimentally observable. However, despite these successes, general, quantitative, and predictive synthesis-structure-property relationships for metallic glasses remain elusive. 

Nanodiffraction, especially with electrons, provides additional information about medium-range order inaccessible to other techniques by matching the probe beam size to the structural length scale of interest \cite{Voyles2026}. A variety of methods have been used to extract that information, based either on intuition about important features, comparison to models, or comparison to simulations. Fluctuation electron microscopy (FEM) studies the spatial variation in diffraction using the normalized intensity variance, $V$~\cite{voyles2002fluctuation,treacy2005fluctuation}. Intuitively, large $V$ means heterogeneous structure and small $V$ means homogeneous structure. Quantitatively, $V$ is connected to 3- and 4-body atom position correlation functions and can be analyzed to extract various ordering length scales using approximate models. FEM data have also been used in structure optimization approaches to constrain atomistic models (at large computational expense). Angstrom beam electron diffraction (ABED) compares individual nanodiffraction patterns by hand to a simulated library of patterns from Molecular dynamics (MD) structures to identify one at a time meaningful atomic motifs \cite{Hirata2011,Hirata2014}. It is a strong existence proof for those atomic motifs, but does not scale well to the full complexity of glass structure. Angular correlations in nanodiffraction have also be studied using various metrics, as a window on rotational symmetries in atomic structure\cite{liu2013systematic,Im2018,huang2022correlation}. All of these nanodiffraction analysis approaches have been used to gain greater understanding of metallic glass structure, but the insights remain mostly qualitative, and the process is often bespoke for each experiment. There remains a need for a more generic and automatic method to extract structural descriptions or other physically meaningful quantities directly from nanodiffraction data.  

Machine learning in the form of variational autoencoders (VAEs) may provide such an approach. Recent work has demonstrated that VAEs can learn low-dimensional representations of large microscopy and diffraction datasets by compressing images into latent variables that retain reconstructable structure \cite{kingma2013auto,higgins2017beta}. VAEs have been applied to electron nanodiffraction from crystalline samples to identify latent variables that organize diffraction datasets according to structural similarity and spatial variation \cite{bridger2023versatile}, and to atomic-resolution STEM imaging for unsupervised anomaly detection \cite{prifti2023variational}. More broadly, VAEs offer a general framework for discovering order parameters and reduced descriptions and for linking learned latent variables to physically meaningful modes of structural variation in disordered systems \cite{kalinin2021exploring,valleti2024physics}. A related line of work explicitly addresses the simulation-to-reality gap in electron microscopy by combining VAEs with parameter-estimation procedures, demonstrating that simulation-trained latent representations can be aligned with experimental measurements while remaining sensitive to genuine physical differences \cite{vanhulst2026bridging}. Despite these successes, the latent spaces in these studies are largely interpreted qualitatively and have not yet been extended to the highly complex data originating from amorphous materials.

In this work, we develop a VAE trained exclusively on simulated nanodiffraction patterns from Cu--Zr metallic glass atomistic models quenched using MD at a range of cooling rates. The VAE was trained on simulated patterns from only two quench rates (QRs), without QR labels. It was then evaluated, without retraining on two QRs absent from training, one between the training QRs and one beyond the training QRs. The VAE organizes the data in the latent space by QR and, in turn, by the underlying potential energy state of the glass, even for the unseen QRs. Analysis of the encoded images demonstrates that the VAE representation identifies subtle differences in glass structure that are not distinguishable with conventional statistical analysis methods of the nanodiffraction images and are barely distinguishable from the pair distribution function and structure factor derived directly from the MD data. The latent differences can be connected directly to the underlying potential energy of the glass. 

Finally, the simulation-trained VAE is applied to an \textit{experimental} Cu--Zr nanodiffraction data set that is genuinely out of distribution in composition, thickness, probe convergence angle, and noise statistics. The experimental data reconstruct reasonably well, and the VAE places them in a distinct cluster in the latent space, separate from the simulated data sets. Although attempts to connect the latent representation of the experimental glass to its thermodynamic state were unsuccessful, it is nonetheless significant that the narrowly trained VAE is capable of differentiating and distinctly clustering this vastly different glass. Together, these results are a strong indicator that nanodiffraction images of metallic glasses encode information about their thermodynamic state that has not previously been observed and that VAEs offer the potential to elicit this information in actionable and informative ways. 

The remainder of the paper is organized as follows. Section~\ref{sec:methods} describes the methods applied to generate data using MD, to construct and train the VAE, and to generate the experimental nanodiffraction data set. Section~\ref{sec:Results} presents the results and analysis of the VAE applied to both the simulated and experimental data sets. Finally, Section~\ref{sec:Conclusions} provides some concluding remarks and opportunities for future research. 

% ============================================================
\section{Methods}
\label{sec:methods}

% ------------------------------------------------------------
\subsection{Molecular dynamics and nanodiffraction simulations of Cu--Zr glasses}

MD simulations using the LAMMPS package \cite{plimpton1995fast} with the embedded-atom method (EAM) potential of Mendelev \textit{et al.}~\cite{mendelev2019development} were used to generate a total of 800 Cu$_{64}$Zr$_{36}$ metallic glass structures, each of size \(10~\mathrm{nm}\times 10~\mathrm{nm}\times 5~\mathrm{nm}\), at four distinct quench rates (200 at each QR). Each model was independently initialized and equilibrated as a liquid at 1250 K, then cooled to 300~K at one of four cooling rates: \(5\times10^{10}\), \(5\times10^{11}\), \(5\times10^{12}\), or \(5\times10^{13}~\mathrm{K\,s^{-1}}\), denoted QR10, QR11, QR12, and QR13, respectively. Details of the MD simulations can be found in the Supplementary Materials. This simulated dataset provides a varied ensemble of nanodiffraction data from glasses with different thermal histories and creates the opportunity to relate potential energy per atom, i.e. stored enthalpy, directly to nanodiffraction data.

Nanodiffraction patterns were simulated from each model using the multislice algorithm \cite{kirkland2010advanced} implemented in \textnormal{abTEM}~\cite{madsen_abtem_2021}. The simulations used parameters including probe semi-convergence angle, acceleration voltage, and detector geometry typical for experimental nanodiffraction on metallic glasses (5 nm thick samples are difficult but not impossible to achieve experimentally). The projected electrostatic potential was sampled on a \(2048 \times 2048\) real-space grid with a slice thickness of 0.1 nm. A convergent electron probe with an acceleration voltage of \(200~\text{kV}\) and a semi-convergence angle of \(\alpha = 2.5~\text{mrad}\) was used. The semi-convergence angle corresponds to a coherent probe diameter of 0.518 nm. 

\begin{figure}[!htbp]
  \centering
  \includegraphics[width=0.98\linewidth]{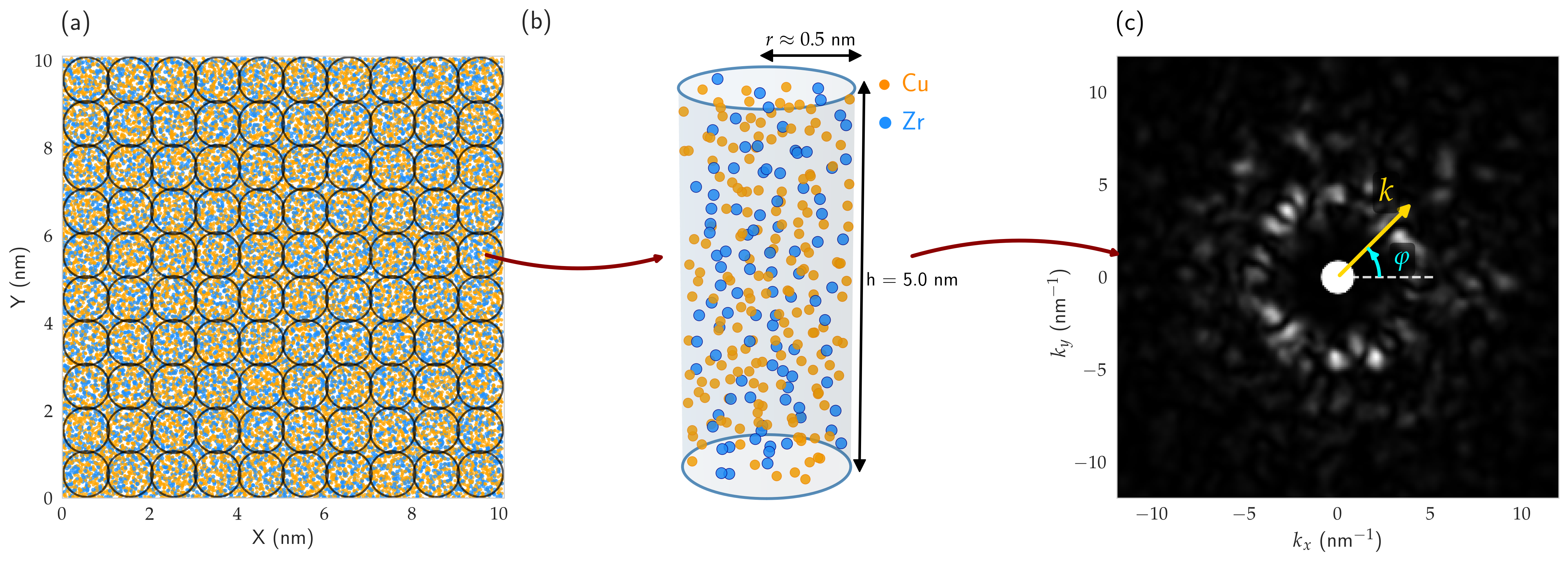}
  \caption{
  Schematic of nanodiffraction image generation.
  (a) Simulated Cu$_{64}$Zr$_{36}$ metallic glass with a $10\times10$ probe scan grid (yellow circles denote probe regions).
  (b) Representative cylindrical probe volume used for diffraction image generation.
  (c) Representative nanodiffraction pattern recorded at a single probe position. \textbf{This same $\pm 12$ nm$^{-1}$ field of view is used for all later simulated diffraction patterns.}
  }
  \label{fig:probe_scan}
\end{figure}

As illustrated in Figure~\ref{fig:probe_scan}(a), a \(10\times10\) simulated probe scan with 1 nm step size produced 100 diffraction patterns per model glass. The scan step of approximately twice the probe diameter minimized probe overlap between scan positions. In the column approximation, each probe position sampled a cylinder of material with thickness 5 nm and radius $\sim 0.5$ nm, as illustrated in Figure~\ref{fig:probe_scan}(b). We considered the simulated diffracted patterns up to a scattering angle of 30~mrad ($k_{\max} \approx 12~\mathrm{nm}^{-1}$), capturing the first two diffuse diffraction rings as illustrated in Figure~\ref{fig:probe_scan}(c). All diffraction patterns were stored as \(256\times256\) intensity arrays, preprocessed and normalized as described in the Supplementary Material. They were analyzed in both rectangular $(k_x, k_y)$ coordinates and polar coordinates $(k, \varphi)$, as indicated in Figure~\ref{fig:probe_scan}(c). 

% ------------------------------------------------------------
\subsection{Variational autoencoder architecture and training}

We adopted a convolutional $\beta$-variational autoencoder ($\beta$-VAE) \cite{kingma2013auto, rezende2014stochastic, higgins2017beta} to analyze the diffraction data. A VAE is a probabilistic latent variable model that learns an encoder and a decoder jointly. Given an input diffraction image $x$, the encoder produces the parameters of an approximate posterior distribution over latent variables, $q_\phi(z|x)$, which we model as a diagonal Gaussian with mean and log-variance predicted by a convolutional neural network. A latent sample $z$ is drawn using the reparameterization trick so that gradients can flow through the sampling operation \cite{kingma2013auto}. The decoder then maps $z$ back to an image $\hat{x}$ through $p_\theta(x|z)$, yielding a reconstruction that is constrained by both data fidelity and a structured latent-space prior. Training is performed by minimizing the $\beta$-weighted negative evidence lower bound (ELBO),
\begin{equation}
\mathcal{L}_{\beta}(\theta,\phi)
= \mathbb{E}_{q_\phi(z|x)}\bigl[-\log p_\theta(x|z)\bigr]
+ \beta\,\mathrm{KL}\bigl(q_\phi(z|x)\,\|\,p(z)\bigr),
\label{eq:vae_loss}
\end{equation}

where KL$(\cdot \| \cdot)$ denotes the Kullback-Leibler divergence and $p(z)=\mathcal{N}(0,I)$ is the standard normal prior. The first term encourages accurate reconstructions, which are essential for diffraction data because meaningful information is concentrated at specific radii $k$, and small shifts or blurring of ring positions can correspond to real changes in short-range order. The second term regularizes the latent representation toward the standard normal prior, which promotes latent-space smoothness, enables interpolation between nanodiffraction patterns, and improves the stability of downstream analyses that rely on distances and clustering in latent space. We use the $\beta$-VAE formulation \cite{higgins2017beta} to explicitly control the trade-off between reconstruction precision and latent-space regularity. The weight $\beta$ is treated as a tunable hyperparameter and is ramped from zero to its final value during training. Additional details, including the complete architecture, hyperparameter selection, and training procedure are given in the Supplementary Material. 

The full dataset covers the four QR conditions, QR10--QR13 described above, with 20,000 diffraction images per QR (200 glass models $\times$ 100 patterns), or 80,000 images in total. The data are divided at the model level, so that all 100 patterns from a given model belong to the same subset. The data are then divided into three sets:
\begin{itemize}
    \item \textbf{Training set:} 50 randomly selected models each from QR10 and QR12 (5,000 images per QR, 10,000 in total). These images are pooled, shuffled, and randomly split into an 80\% training split and a 20\% validation split. Model selection and hyperparameter tuning are performed using the validation split (additional details are provided in the Supplementary Material).
    \item \textbf{Held-out test set:} The remaining 150 models each from QR10 and QR12 (15,000 images per QR, 30,000 in total). These glasses are not used in training but share its quench rates, and therefore test generalization to new models.
    \item \textbf{Unseen-QR test set:} All 200 models each from QR11 and QR13 (20,000 images per QR, 40,000 in total). The model is not trained on any patterns from QR11/QR13, yet they remain structurally similar to the QR10/QR12 glasses.
\end{itemize}

Together, the two test sets contain 70,000 images from 700 glass models. They are designed to probe whether the VAE model, trained only on QR10 and QR12, can reconstruct previously unseen diffraction images (held-out test set) and, more importantly, whether it learns a transferable representation of diffraction morphology that extends to quench conditions not present during training via the unseen-QR test set. (We reserve the term out-of-distribution for the experimental Cu--Zr dataset described in Section~\ref{sec:experimental_dataset}.) Accordingly, we evaluate both reconstruction fidelity and the structure of the learned latent representation, testing whether it organizes diffraction patterns into separable families and captures systematic, physically interpretable variations associated with quench history rather than incidental pixel-level differences. Importantly, the QR labels are never provided to the VAE during training as input features, and the VAE objective is fully unsupervised.

% ------------------------------------------------------------
\subsection{Experimental nanodiffraction dataset}
\label{sec:experimental_dataset}

The Cu\(_{65}\)Zr\(_{35}\) metallic glass sample was fabricated using an Optomec MR-7 LENS (Laser Engineered Net Shaping) directed laser deposition system. It has a fiber-delivered Nd:YAG laser ($\lambda$ = 1064 nm, up to 1000 W) that focuses to a spot about 1 mm in diameter on the substrate surface. Prealloyed powder, obtained from AMAZEMET, was produced from ingots with an average composition of 63.53Cu–36.47Zr (at. \%). Energy dispersive X-ray spectroscopy measured the powder at 67.06Cu–31.72Zr (at.\%), with the balance being Al from the sample holder. A double base layer (14 mm $\times$ 2.6 mm) of this powder was deposited on a commercially pure (99.2\%) Zr substrate. A single line was then deposited on top at 250 W, 8.5 mm/s and a powder feed rate of 7.8 g/min. To promote complete mixing and rapid quenching, the line was remelted twice at progressively lower heat inputs: 200 W at 12.7 mm/s, then 120 W at 16.9 mm/s. The cooling rate for the final step was not measured, but it is much lower than the simulation cooling rates and estimated at $<10^4$ K/s.
 
From this material, the transmission electron microscopy (TEM) specimen was prepared using a Zeiss Auriga gallium focused ion beam (FIB) microscope and an FEI Helios G4 Plasma FIB microscope. Nanodiffraction experiments were performed on an FEI Titan (S)TEM operated at 200~kV, utilizing a convergence semi-angle of 1.5~mrad and a diffraction camera length of 300~mm. Diffraction patterns were recorded using a Direct Electron DE-Celeritas camera operating at 1600~fps with a \(1024 \times 1024\) pixel readout. Each pattern integrated 160 frames. Data collection occurred on nine \(12 \times 12\) grids that spanned two separate \(211~\mathrm{nm} \times 211~\mathrm{nm}\) areas. Following alignment and ellipticity correction via the HyperSpy~\cite{hyperspy} and Pyxem~\cite{pyxemorientationmapping2022} packages, the sample thickness for each pattern was estimated from the direct-beam transmittance~\cite{Zhang2016ElasticGlasses}. The sample thickness ranges from around 10 nm to 50 nm.

\begin{figure}[!ht]
  \centering
  \includegraphics[width=.98\linewidth]{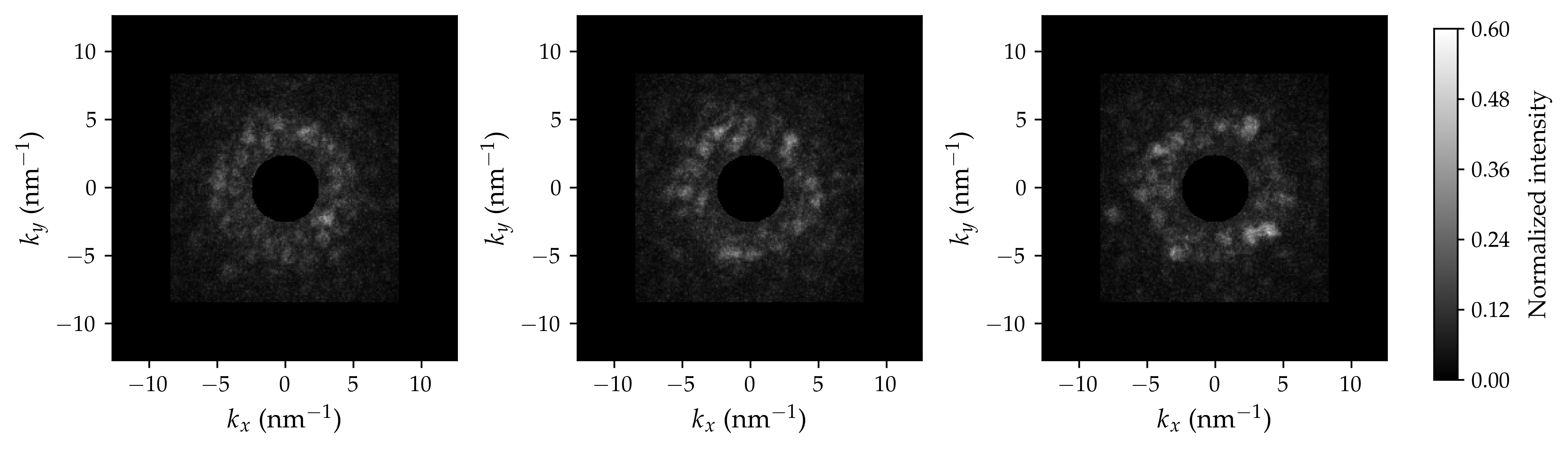}
  \caption{Representative experimental nanodiffraction patterns from the Cu$_{65}$Zr$_{35}$ data set.}
  \label{fig:exp_thickness_examples}
\end{figure}

Representative experimental nanodiffraction patterns are shown in Figure~\ref{fig:exp_thickness_examples}. These experimental patterns are noticeably noisier than the simulated patterns (shown in Figure~\ref{fig:vae_recon_qr2}, top row) and exhibit less distinct, sharply localized intensity features. These experimental images provide a far \textit{out-of-distribution} test for the simulation-trained VAE, including experimental noise characteristics, inelastic scattering, and a significant thickness mismatch that are not present in the purely simulated training dataset. Before analyzing them with the VAE, they were processed using the pipeline detailed in the Supplementary Materials, including reciprocal-space resampling to the same size as the simulated images, central-spot removal, max-based normalization, and low-pass filtering. We additionally examined a second strategy designed to more aggressively enhance peak intensity variations.  This refinement, also described in more detail in the Supplementary Materials, begins with low-pass filtering to suppress high-frequency noise, followed by subtraction of the mean image computed from the dataset to remove non-structural intensity components. Since this operation generates negative-valued pixels, \emph{zero-clipping} is applied, setting all negative values to zero, before final normalization. This procedure enhances high intensity, localized scattering features and reduces broad background variations; however, it is also an aggressive denoising step that may remove weak but potentially informative low-intensity structure.

% ============================================================
\section{Results and discussion}
\label{sec:Results}

% ------------------------------------------------------------
\subsection{VAE accurately encodes structures at unseen quench rates}

The baseline performance of the VAE on the training set is described in the Supplementary Material. Here, the focus is on the performance of the VAE on (i) the held-out test set, comprising the QR10 and QR12 samples not used for training, and (ii) the unseen-QR test set, comprising all the QR11 and QR13 models. This second set represents a mildly out-of-distribution data set with one QR between those in the training set and one outside the training QR range. 

\begin{figure}[!ht]
  \centering
  \includegraphics[width=0.8\linewidth]{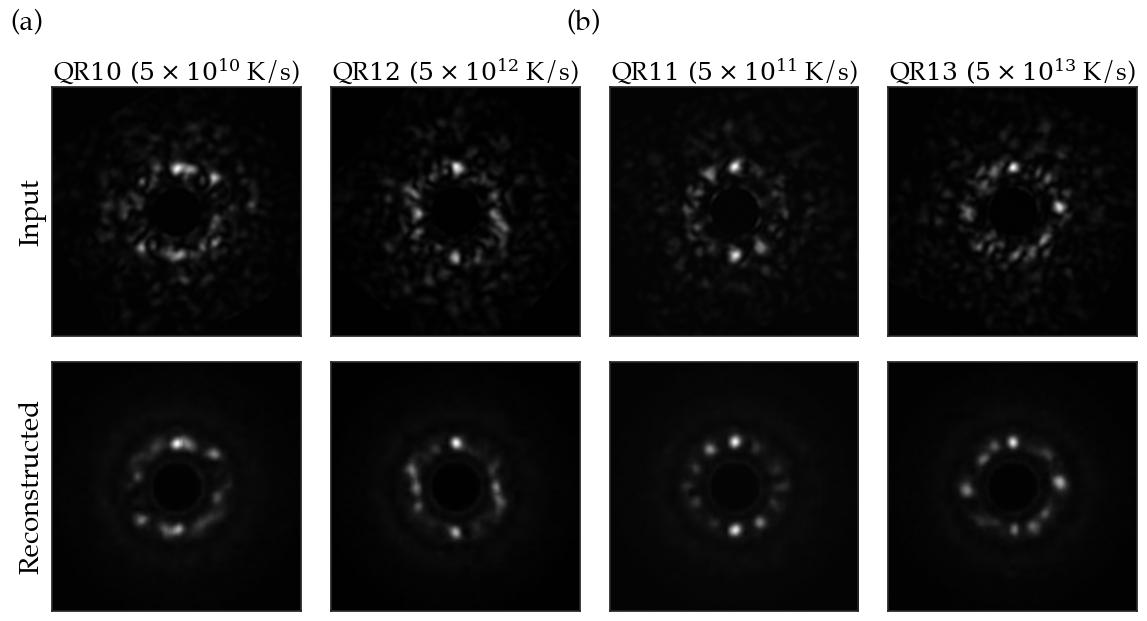}
  \caption{Representative model diffraction images (top) and their VAE reconstructions (bottom). (a) Patterns from QR10 and QR12 images in the training set. (b) Samples from QR11 and QR13 that are not included in the training set. In all cases, the VAE preserves the position of the primary diffuse diffraction ring and associated high intensity features while suppressing smaller features in the raw images.}
  \label{fig:vae_recon_qr2}
\end{figure}

Figure~\ref{fig:vae_recon_qr2} shows representative reconstructions from the VAE for images from QR10 and QR12 in the training set (Figure~\ref{fig:vae_recon_qr2}(a)) and for QR11 and QR13 in the unseen test set (Figure~\ref{fig:vae_recon_qr2}(b)). All the images are consistent with their inputs, reproducing the primary ring position and the dominant intensity distribution without introducing spurious ring-like artifacts. In particular, there is no visual degradation in reconstruction of the QR11 and QR13 images compared to the QR10 and QR12 images.  
The ability to reconstruct these patterns indicates that the learned latent variables encode a continuous, transferable description of diffraction morphology, rather than a QR-specific template restricted to the training dataset. Consistent with this, the reconstruction error on the unseen-QR test set is close to that on the held-out test set (see Supplementary Material). We therefore conclude that the VAE provides a robust representation for subsequent analyses on these unseen QRs. 

\begin{figure}[!ht]
  \centering
  \includegraphics[width=0.85\linewidth]{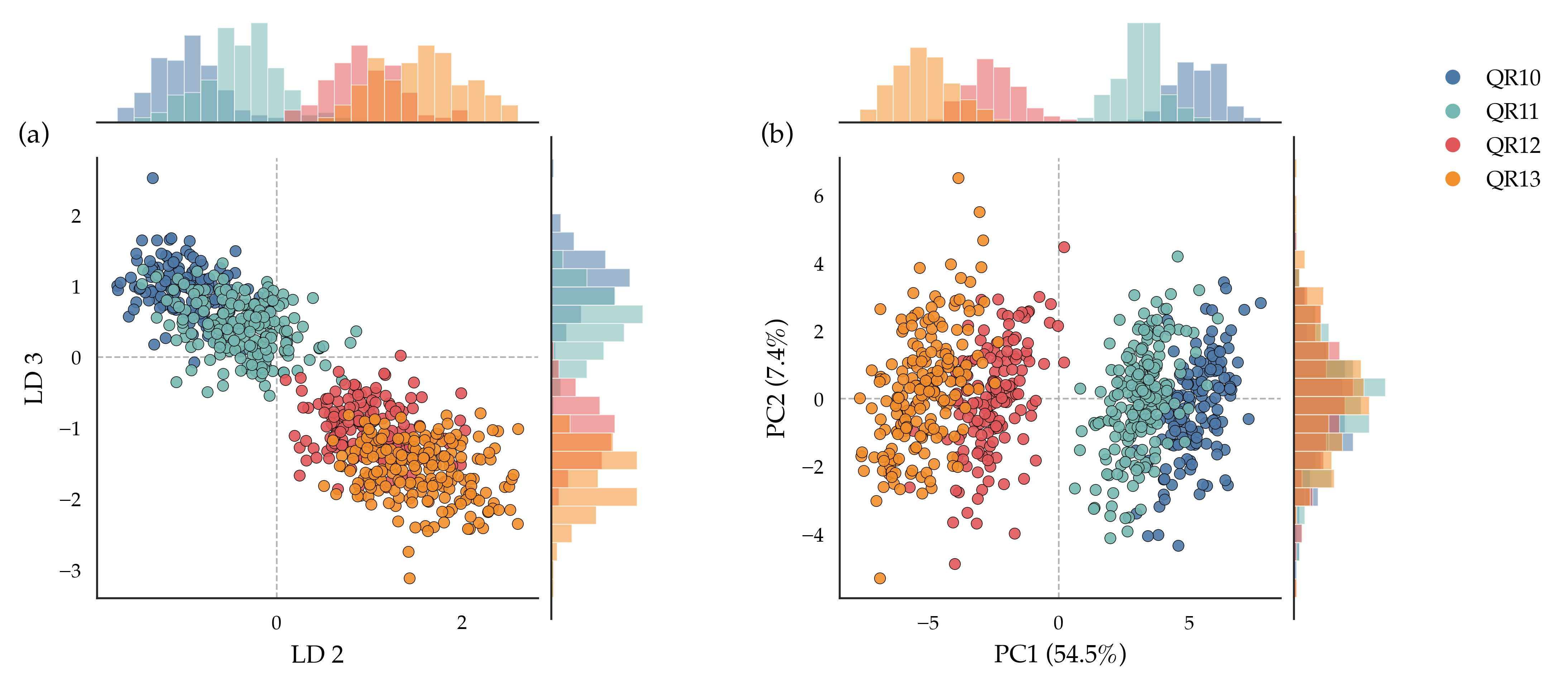}
  \caption{Model-level latent-space projections on the test set for QR10 through QR13. Each point represents a simulated glass model represented by the mean of its 100 image-level embeddings. (a) Two-dimensional projection on latent dimensions 2 and 3 with marginal distributions. (b) Test samples shown in the first two principal directions after principal component analysis and the associated marginal distributions and percentage of the variance captured for each principal component.}
  \label{fig:latent_eval}
\end{figure}

Figure~\ref{fig:latent_eval} presents model-level latent-space projections for the test data from QR10 through QR13, where each point (denoted by the vector $\bar{\mathbf{z}}_s$) corresponds to one glass model and is obtained by averaging the image-level embeddings over the 100 diffraction patterns generated from that model as 

\begin{equation}
    \bar{\mathbf{z}}_s=\frac{1}{100}\sum_{i=1}^{100} \mu(x_{s,i}),
    \label{eqn:avg_latent}
\end{equation}

where $\mu(x_{s,i})$ is a deterministic embedding for the i$^{th}$ image from glass model $s$.
These coordinates summarize the dominant diffraction morphology of the sample in the latent space, while suppressing image-specific fluctuations arising from local sampling.  The plot reveals a clear and structured segregation across all four quench conditions. Figure~\ref{fig:latent_eval}(a) shows the points projected onto latent dimensions LD2 and LD3, the latent dimensions that best illustrate the separation between QR10 and QR12 data sets, along with their marginal distributions. The samples clearly arrange along the diagonal, with QR10 occupying one end, followed by QR11, then QR12, and QR13. Because LD2 and LD3 were selected using QR10 and QR12 alone, the placement of QR11 and QR13 along this diagonal is not an artifact of the choice of dimensions. This ordered progression is reproduced in the first two principal directions of the latent space in Figure~\ref{fig:latent_eval}(b). The first principal component strongly segregates the samples by quench rate, indicating that the ordering is a property of the learned representation rather than a particular latent-dimension projection.

Adjacent rates partially overlap, most noticeably QR10 with QR11 and QR12 with QR13. This is expected given that quench rate acts as a continuous control parameter and each glass model embedding aggregates local diffraction variability across many probe positions. The separation between QR11 and QR12 is larger than that within either adjacent pair, which may partly reflect that QR10 and QR12 anchor the training distribution.

QR labels are never used as inputs, so the emergence of a rate-ordered arrangement indicates that the VAE has learned transferable descriptors of diffraction morphology that generalize to unseen quench conditions (QR11 and QR13) along the same QR axis, rather than memorizing patterns specific to the training set. The two unseen rates probe both latent-space interpolation (QR11) and extrapolation (QR13). This suggests that the latent space encodes a continuous direction of structural change rather than two discrete training classes. However, neither QR11 nor QR13 produces glasses that are dissimilar enough from those in the training set that we would consider them to be significantly out-of-distribution. We test the model on a genuinely out-of-distribution experimental dataset in Section~\ref{sec:experimental_embedding}.

% ------------------------------------------------------------
\subsection{VAE encoding distinguishes otherwise indiscernible differences in energy and structure}

\begin{figure}[!ht]
    \centering
    \includegraphics[width=0.85\linewidth]{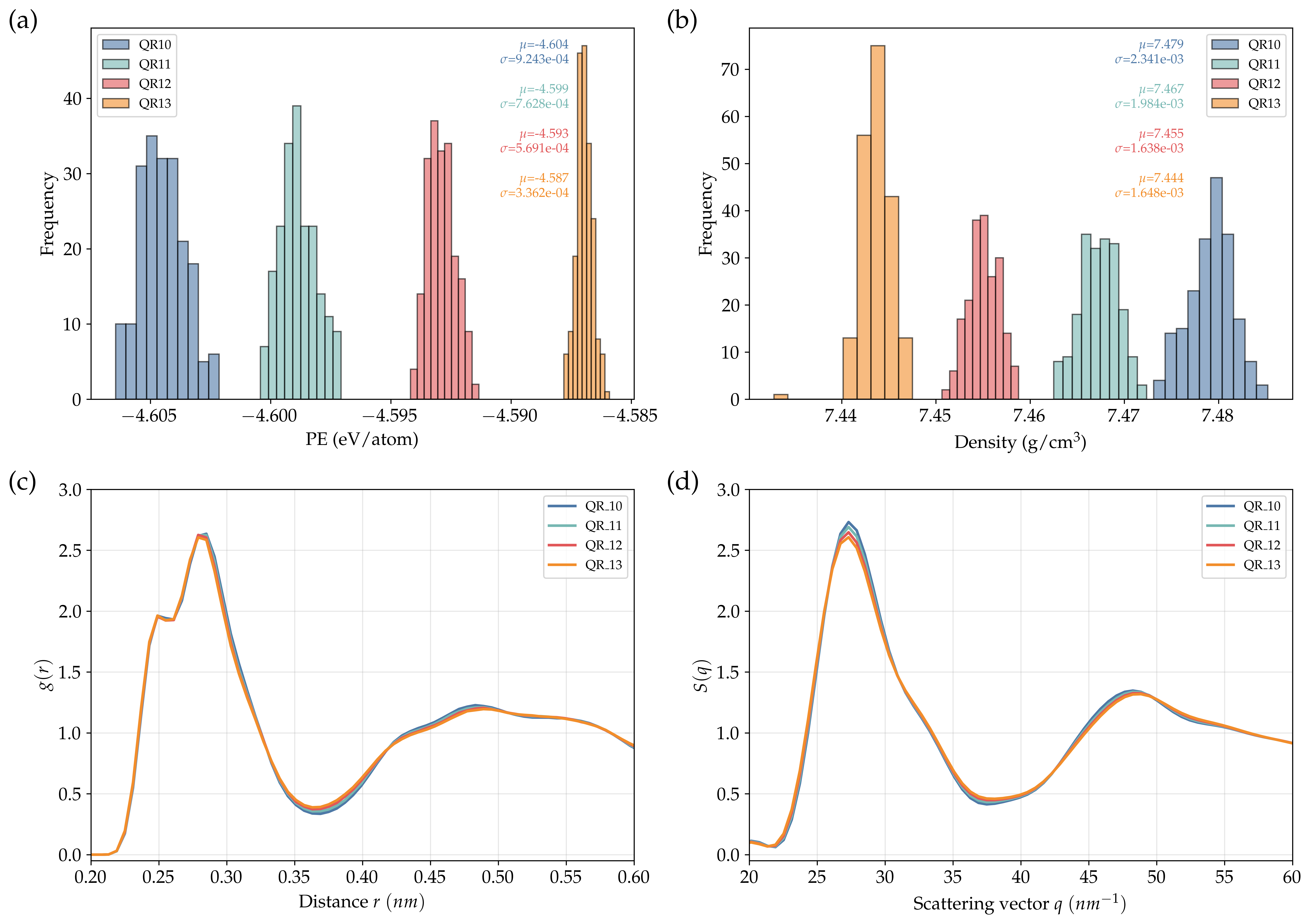}
    \caption{Statistical analysis of the simulated Cu$_{64}$Zr$_{36}$ metallic-glass models across quench rates QR10--QR13. (a) Histogram of average potential energy per atom. (b) Histogram of mass density. (c) Pair distribution function $g(r)$. (d) Static structure factor $S(q)$. The density decreases and potential energy increases systematically with increasing quench rate, as expected, while $g(r)$ and $S(q)$ exhibit only very small changes with QR.}
  \label{fig:PE_lammps_Sq}
\end{figure}

\begin{figure}[!ht]
  \centering
  \includegraphics[width=0.98\linewidth]{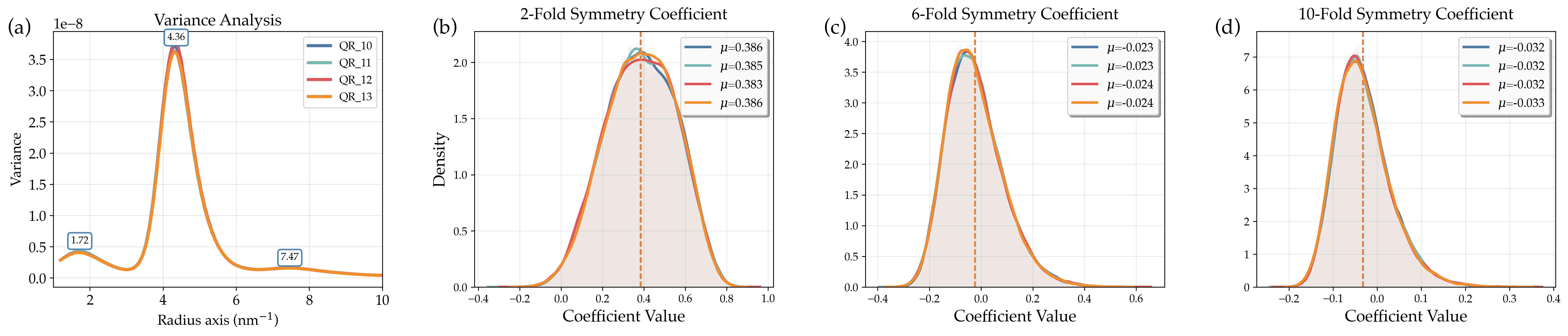}
  \caption{Conventional statistical analysis of nano-diffraction images fails to distinguish energetically distinct but structurally similar glasses. (a) Radial variance profiles of the simulated Cu$_{64}$Zr$_{36}$ nanodiffraction patterns across quench rates QR10--QR13, showing identical characteristic peaks at approximately $1.72$, $4.36$, and $7.47~\mathrm{nm}^{-1}$. (b)--(d) Distributions of the rotational symmetry coefficients calculated from the 20,000 simulated Cu$_{64}$Zr$_{36}$ nanodiffraction patterns per QR across QR10--QR13: (b) 2-fold, (c) 6-fold, and (d) 10-fold symmetry coefficients. The distributions are statistically identical across quench rates, indicating that the statistics cannot discriminate among the four QR conditions.}
  \label{fig:variance_symmetry}
\end{figure}

Over the range of quench rates investigated in the training and test data sets, the glass structure varies only modestly via conventional metrics. Figures~\ref{fig:PE_lammps_Sq}(a) and (b) show the average potential energy per atom and density for the 200 models at each QR, respectively. They vary systematically with QR as expected, but only by  0.4\% in PE/atom and 0.5\% in density. Figures~\ref{fig:PE_lammps_Sq}(c) and (d) show very small variation with QR in the total pair distribution functions $g(r)$ and structure factors $S(q)$, as well ($q = 2\pi k$). Figure~\ref{fig:variance_symmetry} shows that conventional analysis of the simulated nanodiffraction data also does not show large differences with QR.  Figure~\ref{fig:variance_symmetry}(a) shows the radial variance of the simulated nanodiffraction patterns and Figure~\ref{fig:variance_symmetry}(b)--(d) shows the distribution of the 2-, 6-, and 10-fold rotational symmetry coefficients~\cite{huang2022correlation}, all as a function of QR. Although these metrics are sensitive to aspects of structure like icosahedral ordering under favorable circumstances, none of them show statistically measurable differences with QR over the simulated range. Additional details on the statistical analysis of the nanodiffraction images can be found in the Supplementary Materials.

\begin{figure}[!ht]
\centering
\includegraphics[width=0.75\linewidth]{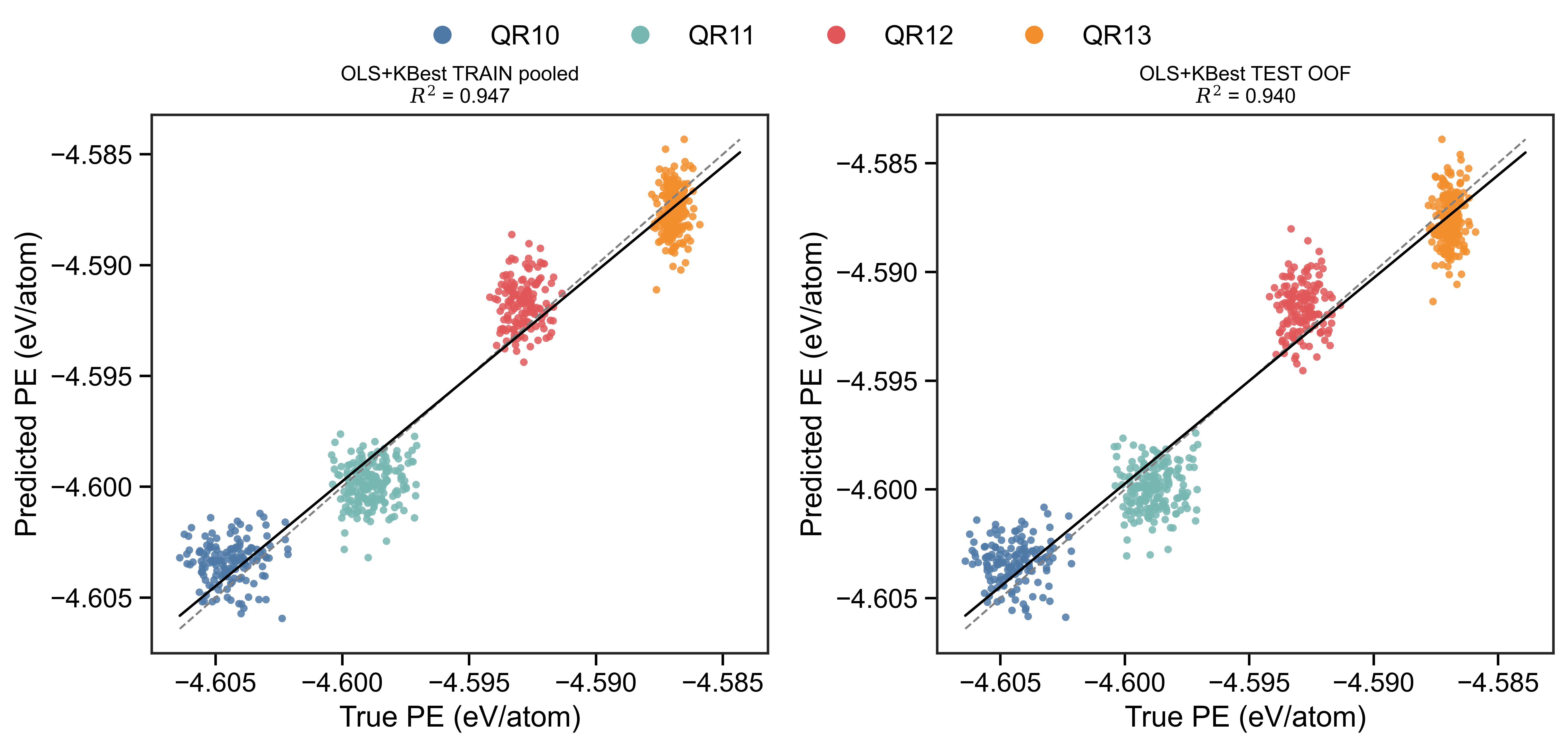}\caption{Model-level PE prediction from VAE latent embeddings using OLS regression with four-fold cross-validation on the test set. Left: pooled in-fold training predictions. Right: out-of-fold test predictions.}
\label{fig:pe_prediction}
\end{figure}

The VAE captures the structural variations with QR and PE much more strongly, despite not seeing the atomic structure itself. We fit a simple ordinary least squares (OLS) regression model from the model-averaged latent vector $\bar{\mathbf{z}}_s$ from Eq.~\eqref{eqn:avg_latent} for sample $s$ to the corresponding average atomic PE of the sample. Figure~\ref{fig:pe_prediction} shows the results of the OLS fit using four-fold cross-validation on the test set, showing both pooled in-fold training predictions and out-of-fold (OOF) test predictions. The model achieves a very strong correlation between predicted and true PE, with $R^2=0.947$ on the pooled training data and $R^2=0.940$ on OOF test models. We caution that this $R^2$ is computed on a cross-validation split of the simulated dataset on which the latent representation was learned; a strict held-out QR test (training the OLS regression on QR10\,+\,QR12 only and predicting PE for QR11\,+\,QR13) yields $R^2 = 0.835$. As an additional baseline, restricting the regression to PC1 of the aggregated latent vectors yields $R^2 = $\,0.755, indicating that much of the information that correlates with PE is embedded in the leading latent PCA mode. This is further confirmed in the Supplementary Material, where we fit a neural network regression between the VAE embedding coordinates and the PE and employ Shapley Additive Explanations to interpret the latent dimensions. 

However, no matter the predictive model, the comparable performance between training and OOF testing further strengthens the observation that the PE is indirectly encoded in the latent representation of the diffraction patterns in a simple and generalizable way. 

Taken together, Figures \ref{fig:PE_lammps_Sq}, \ref{fig:variance_symmetry} and \ref{fig:pe_prediction} point to an important conclusion: The VAE latent space representation of nanodiffraction data captures some aspect of the data that is sensitive to the glass thermodynamic state in a way that other structural characterizations are not. The differences in PDF and structure factor with QR are systematic but small. They certainly require a synchrotron or neutron source to measure, and even then might be lost in experimental uncertainty. The differences in established, heuristic statistics calculated from nanodiffraction are, if anything, smaller and even more difficult to measure. Even if the variations captured by the VAE latent representation are primarily associated with density, the ability to distinguish glasses whose densities differ by less than 0.5\% directly from nanodiffraction patterns is itself a significant result.

To identify the features in the nanodiffraction patterns that are predictive of PE, we perform a SHapley Additive exPlanations (SHAP) analysis of the neural network predictions using a common PCA basis, as detailed in the Supplementary Material. Interestingly, PC1 of this shared PCA basis, obtained from the individual-image latent embeddings prior to aggregation,  accounts for 26.1\% of the normalized SHAP importance for PE prediction, while accounting for only 5.7\%, 2.9\%, and 3.3\% for the prediction of the 2-fold, 6-fold, and 10-fold symmetry coefficients, respectively. Furthermore, the first three PCs collectively account for 57.8\% of the normalized SHAP importance for PE prediction. These results suggest that the leading latent directions capture variations associated with PE that are not adequately characterized by conventional rotational symmetry coefficients.

Decoding traversals along PC1 and the most important PCs identified by SHAP, again detailed in the Supplementary Materials, provides further insight into the diffraction features associated with PE. Traversals in the directions associated with higher predicted PE reveal an increase in the intensity of the first diffuse diffraction ring, including the strengthening of localized high-intensity features approximately 180$^\circ$ apart, with relatively little change in their angular positions. In contrast, the traversals associated with the symmetry coefficients exhibit more pronounced changes in the angular distribution and periodicity of these intensity features. These observations suggest that the VAE captures subtle variations in the intensity distribution along the first diffraction ring that are not adequately characterized by conventional rotational symmetry coefficients alone.

The ability to determine thermodynamic state directly from spatially-resolved nanodiffraction data raises a number of interesting possibilities. For example, we could map the difference in enthalpy caused by variation in cooling rate from the inside of a quenched rod to the outside, or from the wheel side to the air side of a melt-spun ribbon. It might also be possible to determine variations in enthalpy frozen in by the melting and extremely rapid quenching of shear bands \cite{Lewandowski2006}. More generally, this result points to the possibility of deriving other useful physical quantities, such as elastic modulus or hardness, directly from nanodiffraction data using similar models built on top of VAEs.  

% ------------------------------------------------------------
\subsection{Experimental data can be embedded in the simulation-trained VAE latent space}
\label{sec:experimental_embedding}

\begin{figure}[!ht]
  \centering
  \includegraphics[width=0.98\linewidth]{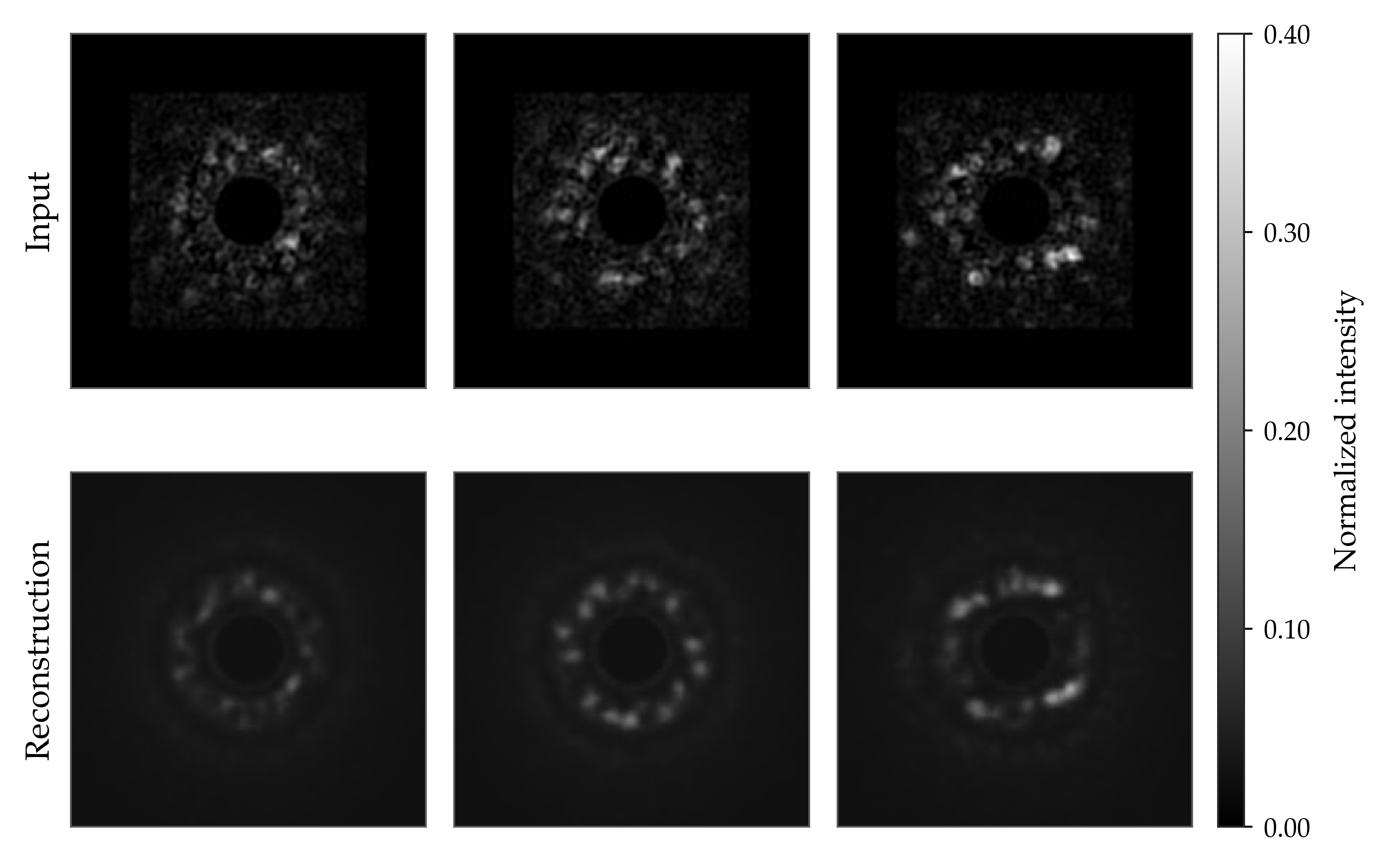}
  \caption{Representative experimental diffraction images after pre-processing as described in the text (top) and their simulation-trained VAE reconstructions (bottom). Pre-processing before VAE analysis is discussed in the Supplementary Materials.}
  \label{fig:exp_recon_comparison}
\end{figure}

Figure~\ref{fig:exp_recon_comparison} shows that the same VAE, trained only on simulation data, can also reconstruct experimental nanodiffraction data obtained from a rapidly quenched Cu$_{65}$Zr$_{35}$ sample with a composition slightly different from that of the simulated Cu$_{64}$Zr$_{36}$ models. The reconstruction quality is poorer than for the simulated images in Figure \ref{fig:vae_recon_qr2}, but strong features are preserved. Weaker, more diffuse, features are lost. Quantitative measures of reconstruction accuracy are given in the Supplementary Material. This level of transferability between a model trained entirely on simulations to experimental data is unusual in electron microscopy due to the numerous non-idealities in the experiments. These include shot noise in the electron signal, detector noise, and inelastic scattering background. In this case, the experiments and simulations also differ in sample thickness, with the experimental sample being 2-10$\times$ thicker than the simulations, and even in probe convergence angle (1.5 mrad in experiments \textit{vs.} 2.5 mrad in simulations). Extensive efforts have been put forward to include experimental non-idealities in simulations \cite{RangelDaCosta2021} or to use generative adversarial networks to corrupt perfect simulations to follow flawed experiments \cite{Khan2023}. None of that was necessary here.

In addition, a perfect reconstruction may not be the most useful reconstruction for amorphous nanodiffraction. The experimental patterns contain a broad spectrum of features, while they represent real scattering from the sample, they may not represent interesting and useful atomic structure. Strong, symmetric speckles seem likely to arise from meaningfully ordered regions, organized in pseudo-planar arrangements of atoms. Weak, small, asymmetric features may be more likely to arise from chance correlations of scattering from atoms well-separated from one another through the thickness of the sample (at the top and bottom of the tube in Figure \ref{fig:probe_scan}). Although more research is required, a simplified reconstruction with a lower quantitative score may indicate that the VAE is capturing \textit{important} features and leaving out some unimportant ones. 

\begin{figure}[!ht]
  \centering
  \includegraphics[width=0.9\linewidth]{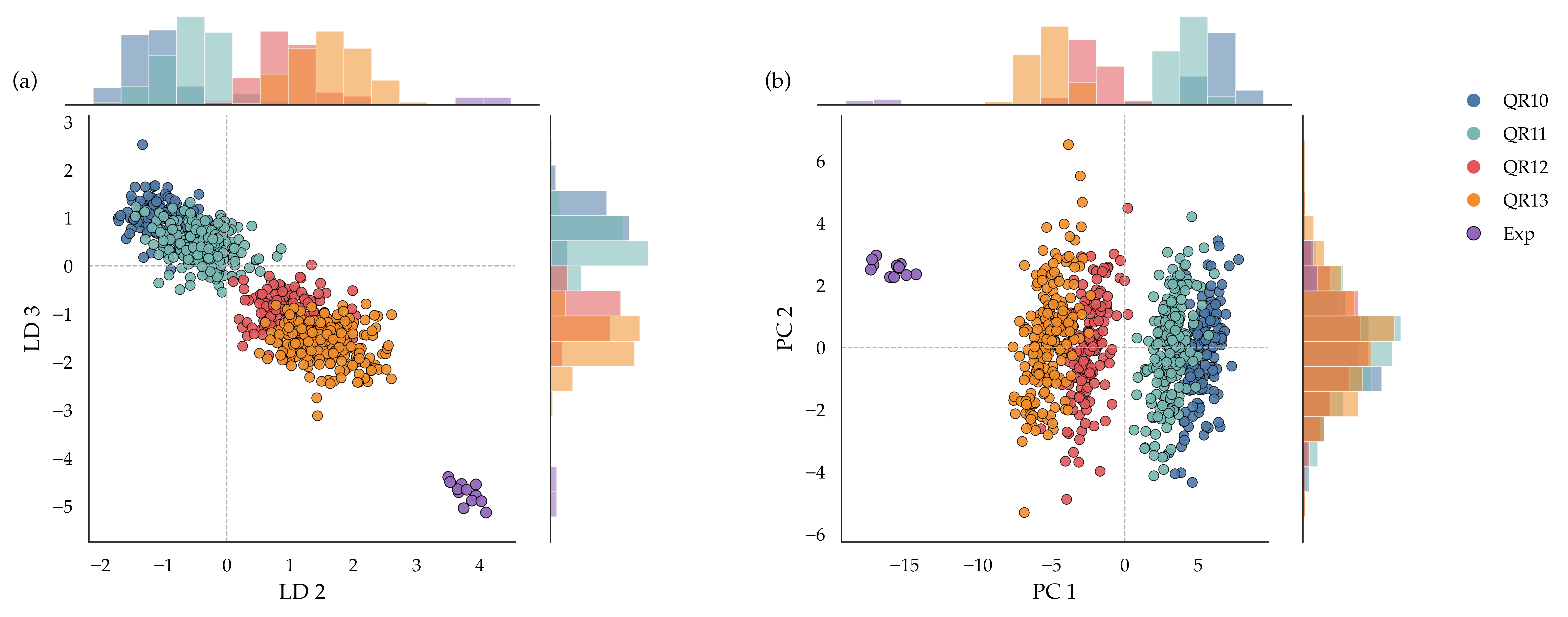}
  \caption{Latent-space embedding of simulated datasets (QR10--QR13) together with the experimental nanodiffraction dataset. (a) Embeddings shown in latent dimensions 2 and 3. (b) Samples shown in the first two principal directions. }
  \label{fig:exp_latent_thickness}
\end{figure}

Figure~\ref{fig:exp_latent_thickness} adds the experimental data to the latent space representations of the simulated data in Figure \ref{fig:latent_eval}.  The experimental results appear as a distinct cluster in the embedding, separate from the simulation results. This result suggests a level of compatibility between experimental and simulated results that potentially allows them to be processed together, even though the experimental data were quenched $\sim 10^6$ times more slowly than the slowest simulations, in addition to the other differences between experiments and simulations. If the experimental results did not possess common structural features, recognizable by the simulation-trained VAE, the embedding would result in a seemingly random arrangement of points in the latent space. The fact that these points cluster means that the VAE is capable of identifying features that are common to all the experimental images, yet distinct from the simulated images.

Unfortunately, prediction of the experimental glass enthalpy from the VAE latent space of the experimental nanodiffraction patterns did not succeed. The location of the cluster of experimental data in the latent space in Figure \ref{fig:exp_latent_thickness} would suggest a \textit{higher} enthalpy, and thus higher quench rate than even the fastest simulated quench, which is not correct. We speculate that this mischaracterization is a result of one or more of the non-matching factors between experiments and simulations. Future work will aim to mitigate the differences between experiment and simulation, enable joint training on both types of data, or explicitly include additional labels (e.g., composition, QR, or other known properties) into the embedding process. 

% ============================================================
\section{Conclusions}
\label{sec:Conclusions}

We have trained a variational autoencoder that extracts interpretable structural information from simulated high-dimensional nanodiffraction data derived from molecular dynamics models of Cu-Zr metallic glass quenched from the liquid at different rates. The VAE learned latent variables that preserve the dominant diffraction features while suppressing stochastic, image-specific fluctuations. The VAE latent space orders the nanodiffraction data by quench rate and model potential energy per atom, both for the quench rates used to train the VAE ($5\times10^{10}$ and $5\times10^{12}$ K/s) and for quench rates not used in training ($5\times10^{11}$ and $5\times10^{13}$ K/s). A simple linear model trained on the aggregated latent vectors predicts the bulk potential energy per atom with high accuracy. Traditional statistical measures of structure from electron nanodiffraction, like the fluctuation microscopy variance and measures of angular symmetry show no meaningful variation with quench rate.

With appropriate data pre-processing, the same VAE reconstructs experimental nanodiffraction from a Cu$_{65}$Zr$_{35}$ metallic glass with good fidelity, despite systematic differences between the experiments and simulations. This result is a true out-of-distribution test, demonstrating that the VAE is sensitive to meaningful features in nanodiffraction, as opposed to simply memorizing the features of the simulated training data. Like each simulated quench rate, the experimental data forms a distinct cluster in the VAE latent space, so the model recognizes it as internally consistent but arising from a different sample than the simulations. However, further work is required to make quantitative predictions of the enthalpy of experimental samples from the VAE analysis of experimental nanodiffraction data.

% ============================================================
\section*{Acknowledgements}

This work has been supported by the National Science Foundation under the Designing Materials to Revolutionize and Engineer our Future (DMREF) program with Award Number 2323718.

% ============================================================
\section*{Data Availability Statement}

Data from this work will be made available upon reasonable request. Please contact the corresponding author for data requests.

\section*{CREDIT Contributions}

\begin{itemize}
    \item Meena: Conceptualization, Methodology, Software, Validation, Formal Analysis, Investigation, Data Curation, Writing - Original Draft, Visualization
    \item Huang: Conceptualization, Methodology, Software, Validation, Formal Analysis, Investigation, Data Curation
    \item Fajardo: Formal Analysis, Investigation, Data Curation
    \item Kung: Formal Analysis, Investigation, Data Curation, Writing - Review and Editing
    \item Peralta: Formal Analysis, Investigation, Data Curation, Writing - Review and Editing
    \item LoTiempo: Formal Analysis, Investigation, Data Curation
    \item Flores: Resources, Supervision, Project Administration, Funding Acquisition
    \item Voyles: Methodology, Investigation, Resources, Writing - Review and Editing, Supervision, Project Administration, Funding Acquisition
    \item Falk: Methodology, Investigation, Resources, Writing - Review and Editing, Supervision, Project Administration, Funding Acquisition
    \item Shields: Conceptualization, Methodology, Investigation, Resources, Writing - Review and Editing, Supervision, Project Administration, Funding Acquisition
\end{itemize}

\section*{Competing Interests}

The authors declare no competing interests. 

\bibliographystyle{unsrt} 
\bibliography{references} 

\end{document}

\maketitle

% ============================================================
\section{Preparation of atomistic simulations}

All simulations were performed using the LAMMPS package \cite{plimpton1995fast} with the embedded-atom method (EAM) potential of Mendelev \textit{et al.}~\cite{mendelev2019development} developed for Cu--Zr alloys and vitrification studies. The simulation box is sized at \(\mathrm{L_x=L_y=10}~\mathrm{nm}\) and \(\mathrm{L_z=5}~\mathrm{nm}\) with a composition of 36~at.\% Zr and 64~at.\% Cu and contains \(31{,}533\) atoms. Each initial structure was energy-minimized with the conjugate gradient method prior to thermal equilibration, with periodic boundary conditions applied in all three directions. 

We performed molecular dynamics simulations using a time step of \(\mathrm{\Delta t = 1}\ \mathrm{fs}\). To obtain a homogeneous liquid state, the system was equilibrated in the liquid phase at \(\mathrm{T=1250}~\text{K}\) and isotropic pressure \(\mathrm{P=1} ~\text{bar}\) for $10\ \mathrm{ns}$ in an NPT (constant number of atoms, pressure, and temperature) ensemble using a Nos\'e--Hoover thermostat and barostat \cite{hoover1985canonical, shinoda2004rapid}. After equilibration, the liquid was linearly cooled from 1250~K to 300~K at one of four cooling rates: \(5\times10^{10}\), \(5\times10^{11}\), \(5\times10^{12}\), or \(5\times10^{13}~\mathrm{K\,s^{-1}}\), denoted QR10, QR11, QR12, and QR13, respectively (the trailing digits indicate the order-of-magnitude exponent of the cooling rate in $\mathrm{K\,s^{-1}}$). After quenching, the system was re-minimized, velocities were reinitialized, and a short microcanonical (NVE) evolution of 1000 steps was performed to sample the glassy state for subsequent structural analysis. The atomic coordinates and potential energies per atom were then recorded for each glass model.

% ============================================================
\section{Nanodiffraction image preprocessing}
\label{subsec:processing_partition}

To facilitate meaningful comparison between simulated and experimental nanodiffraction images, we apply comparable preprocessing procedures to both datasets, with additional refinements for the experimental data. The intent is not to force exact agreement between simulation and experiment, which can differ due to thickness variations, detector response, and other experimental factors, but to reduce avoidable differences in sampling and intensity scaling so that downstream analyses emphasize physically relevant scattering features.

% ------------------------------------------------------------
\subsection{Reciprocal-space resampling and image selection}

Since simulated and experimental datasets can differ in effective camera length, pixel size, and numerical sampling, all images are sampled so that the radial coordinate corresponds to a common reciprocal-space sampling, expressed as a consistent number of pixels per $\mathrm{nm^{-1}}$. To match the reciprocal-space sampling between the simulated and experimental datasets, the experimental diffraction patterns were resampled from their original angular sampling of $0.04367~\mathrm{mrad/pixel}$ to match the nominal simulated sampling of $0.24812~\mathrm{mrad/pixel}$ (approximately $0.09885~\mathrm{nm^{-1}/pixel}$ at an accelerating voltage of 200~kV). Cubic interpolation with anti-aliasing was used to resample the original $1024\times1024$ experimental images to $180\times180$ pixels. The outer five pixels on each side were set to zero to suppress boundary artifacts, and the images were subsequently zero-padded to $256\times256$ pixels to match the input dimensions of the simulation-trained VAE. This procedure provides approximately consistent reciprocal-space sampling without altering the angular extent of the measured data through additional interpolation. The direct beam is several orders of magnitude more intense than the diffuse-scattering signal that carries structural information. To prevent saturation and extreme central intensities from dominating normalization and learning, we apply a circular mask that sets the central intensity to zero within a radius of $25$ pixels (corresponding to ${\sim}$\,2.47~$\mathrm{nm^{-1}}$), focusing the representation on the diffuse rings, particularly the first and second rings in the approximate range of 4 to 8~\(\mathrm{nm^{-1}}\) \cite{pekin2017optimizing}.

Of the 1,296 experimentally acquired diffraction patterns, the 96 patterns with the highest maximum pixel intensities after central-beam masking were excluded, resulting in a dataset of 1,200 diffraction patterns for subsequent analysis.

% ------------------------------------------------------------
\subsection{Rotational alignment and intensity normalization}

To improve rotational consistency for VAE training, the simulated diffraction patterns are aligned by identifying the angular position of the maximum intensity within the first diffuse diffraction ring and rotating each image so that this direction maps to a fixed reference angle. This step standardizes orientation while preserving the intrinsic ring geometry and azimuthal intensity modulation. Rotational alignment is not applied to the experimental patterns because the dominant intensity maxima do not consistently lie within the first diffuse ring, and scattering features associated with crystalline regions in some patterns make the identification of a reliable reference orientation difficult. The experimental patterns are therefore retained in their original angular orientations.

For the simulated diffraction patterns, min--max normalization is performed using the global minimum and maximum pixel intensities computed from the VAE training split. The same normalization parameters are applied to the validation and test images, with intensities clipped to the interval $[0,1]$. For the experimental diffraction patterns, intensities are normalized by the global maximum of the experimental dataset and renormalized after low-pass filtering using the corresponding global maximum. Neither dataset is normalized on a per-image basis, thereby preserving relative intensity variations between diffraction patterns, apart from any clipping.

% ------------------------------------------------------------
\subsection{Frequency-domain filtering}

\begin{figure}[!ht]
  \centering
  \includegraphics[width=\linewidth]{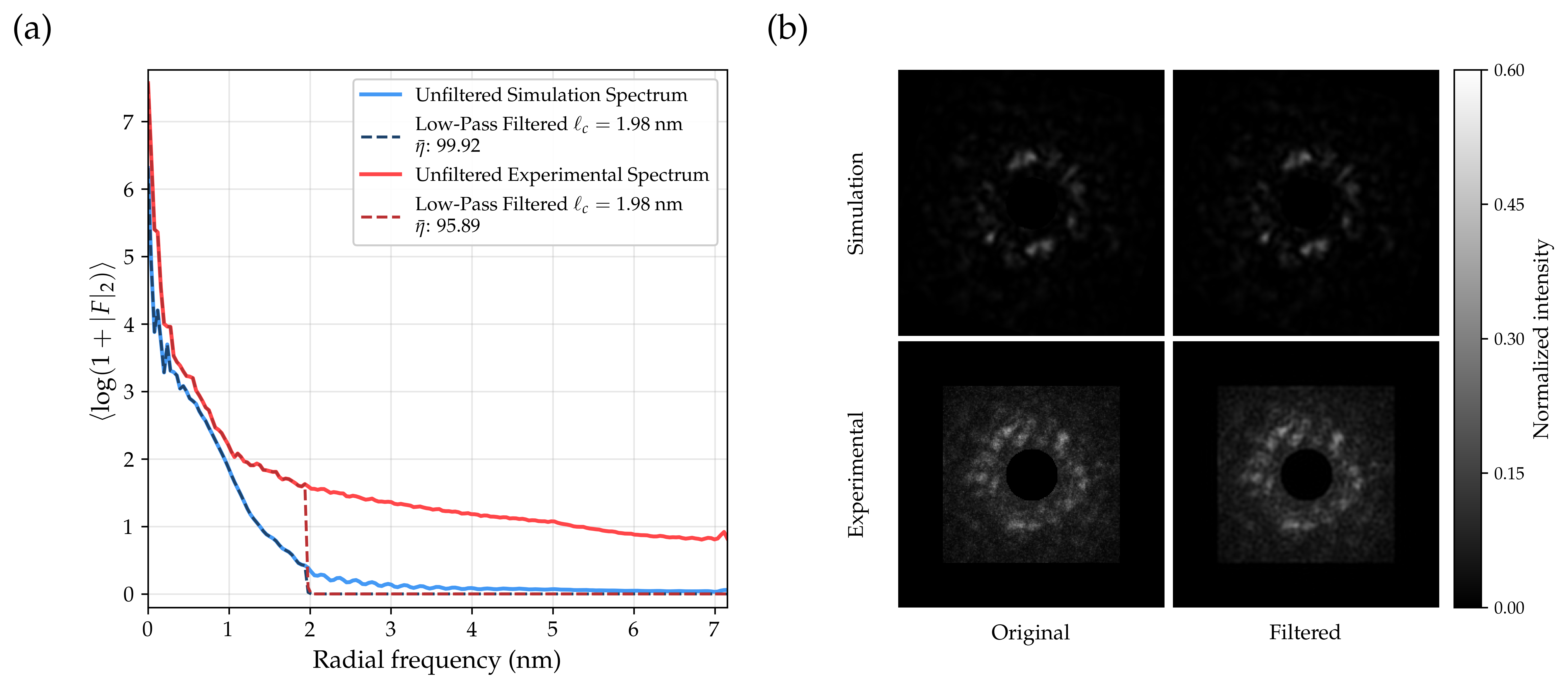}
  \caption{Frequency-domain filtering applied to simulated and experimental nanodiffraction images. (a) Radially averaged, log-compressed Fourier amplitude spectra for the simulated and experimental nanodiffraction images before and after application of a low-pass filter. (b) Representative simulated and experimental nanodiffraction images before and after low-pass filtering ($\ell_c=1.98~\mathrm{nm}$). The mean retained spectral energy after low-pass filtering is $\bar{\eta}_{\text{sim}}=99.92\%$ for the simulated dataset and $\bar{\eta}_{\text{exp}}=95.89\%$ for the experimental dataset.}
  \label{fig:fft_filtering}
\end{figure}

Finally, a low-pass filter with radius 50 pixels, corresponding to a cutoff of $\ell_c=1.98~\mathrm{nm}$, is applied in the frequency domain to suppress high-frequency noise while retaining the dominant structural signal. This improves the reconstruction stability during VAE training and reduces variability in downstream symmetry and variance analyses. As shown in Figure~\ref{fig:fft_filtering}(a), the radially averaged Fourier amplitude profiles confirm that the low-pass filtering attenuates high-frequency content while preserving the primary scattering features. The simulated patterns contain less spectral energy at high spatial frequencies than the experimental patterns, with the filter retaining an average of 99.92\% and 95.89\% of the total spectral energy, respectively. Representative images before and after filtering are shown in Figure~\ref{fig:fft_filtering}(b). Collectively, these steps produce datasets that are more comparable in reciprocal-space sampling and intensity scaling, while still allowing genuine simulation--experiment differences to remain visible in the learned representations and subsequent analyses.
Frequency-domain filtering was performed by computing the two-dimensional discrete Fourier transform (DFT) of each image using the fast Fourier transform (FFT) algorithm, removing Fourier coefficients beyond the cutoff with a circular low-pass mask, and reconstructing the filtered diffraction image in reciprocal space via the inverse FFT. Smoothing is achieved by attenuating the high-frequency content \cite{yan2024fourier}, and we use this formulation to quantify how much spectral energy is removed by the cutoff, following the standard decomposition of Fourier features into amplitudes $|F|$ \cite{gonzalez2009digital}.

For an image $X\in\mathbb{R}^{M\times N}$, we compute the 2D DFT
\begin{equation}
F_{pq}=\sum_{m=0}^{M-1}\sum_{n=0}^{N-1}X_{mn}\exp\!\left[-i2\pi\!\left(\frac{mp}{M}+\frac{nq}{N}\right)\right],
\end{equation}
where $M$ and $N$ are the height and width of the image $X$. We characterize the spectral content via the Fourier magnitude
\begin{equation}
|F_{pq}|=\sqrt{\Re(F_{pq})^2+\Im(F_{pq})^2},
\end{equation}
where $\Re(F_{pq})$ and $\Im(F_{pq})$ are the real and imaginary parts of $F_{pq}$. We apply a circular low-pass mask in the Fourier domain,
\begin{equation}
F^{(\mathrm{LP})}_{pq}=H_{pq}(\ell_c)\,F_{pq},
\end{equation}
where $H_{pq}(\ell_c)=1$ for $\kappa_{pq}\le \ell_c$ and $H_{pq}(\ell_c)=0$ otherwise, with $\kappa_{pq}$ denoting the radial FFT coordinate associated with the index pair $(p,q)$. For the $256\times256$ diffraction images with reciprocal-space sampling $\Delta k=0.09885~\mathrm{nm}^{-1}$/pixel, the Fourier-domain cutoff is given by
\begin{equation}
    \ell_c = \frac{r_c}{N\Delta k},
\end{equation}
where $r_c$ is the filter radius in pixels and $N=256$. The selected radius of $r_c=50$ pixels therefore corresponds to $\ell_c\approx1.98~\mathrm{nm}$.

After low-pass filtering, the retained energy percentage for image $i$ is
\begin{equation}
\eta_i = 100 \times \frac{\sum_{p,q}\left|F^{(\mathrm{LP})}_{pq}\right|^{2}}{\sum_{p,q}\left|F_{pq}\right|^{2}}.
\end{equation}
The average retained energy across the dataset is then
\begin{equation}
\bar{\eta}=\frac{1}{n_{images}}\sum_{i=1}^{n_{images}}\eta_i ,
\end{equation}
where $n_{images}$ is the total number of diffraction patterns included in the average. We compute $\bar{\eta}$ separately over the complete simulated dataset and over the complete experimental dataset.

% ------------------------------------------------------------
\subsection{Experimental preprocessing refinement}
\begin{figure}[!ht]
  \centering
  \includegraphics[width=0.72\linewidth]{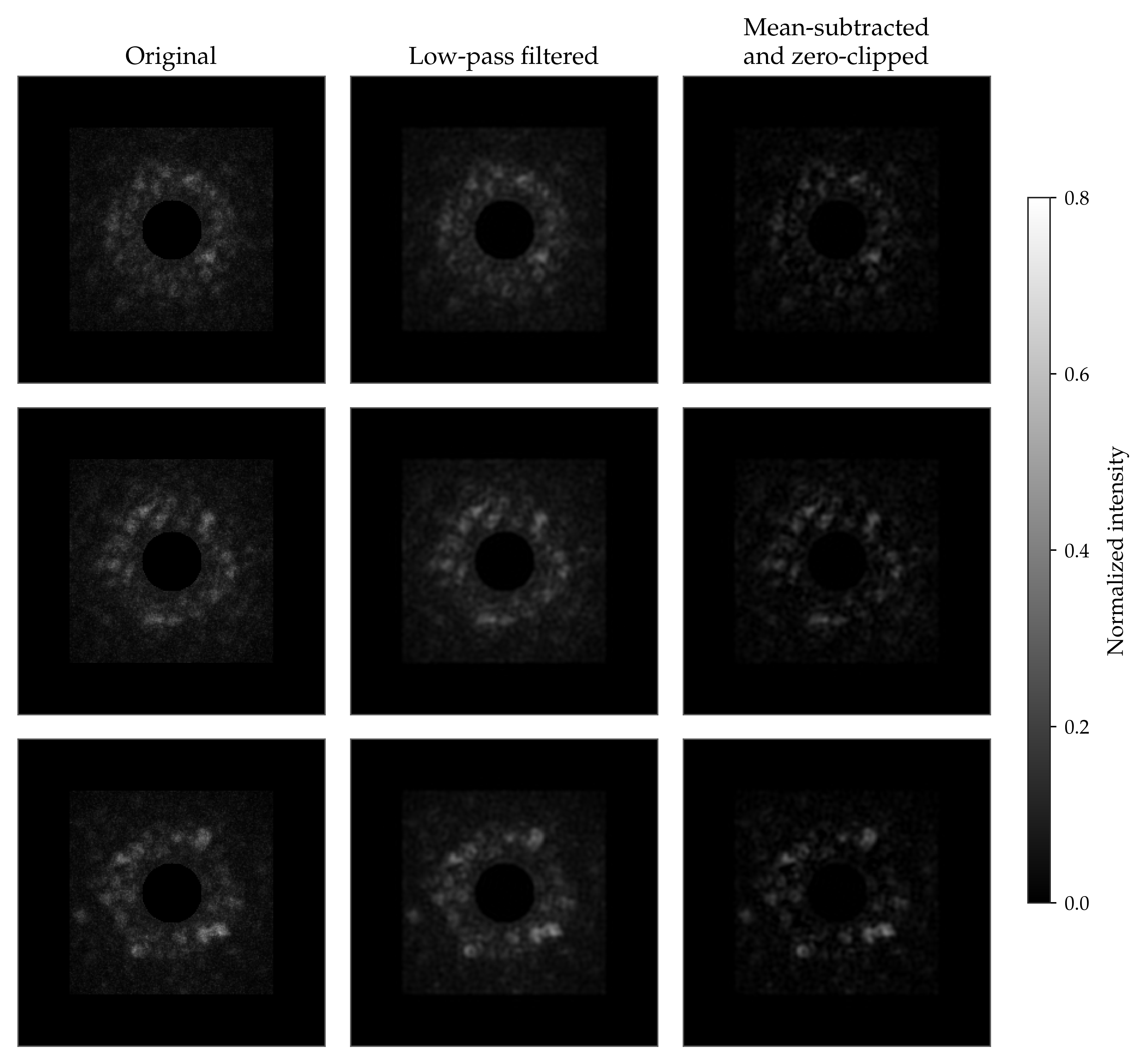}
    \caption{Preprocessing refinement for the experimental nanodiffraction dataset. Representative experimental images are shown in their original form, after low-pass filtering, and after mean subtraction followed by zero clipping. For visualization at each preprocessing stage, intensities are normalized by the maximum intensity over the complete dataset for that stage, allowing relative intensity variations to be compared consistently across the representative images.}
  \label{fig:zero_clip_workflow}
\end{figure}

For the experimental diffraction patterns, we additionally examined a second preprocessing strategy designed to reduce background-dominated intensity variations. As shown in Figure~\ref{fig:zero_clip_workflow}, this refinement begins with low-pass filtering to suppress high-frequency noise, followed by subtraction of 50\% of the dataset-averaged filtered image. Since this operation generates negative-valued pixels, a subsequent \emph{zero-clipping} step is applied, setting all negative values to zero. The resulting images are then renormalized by the global maximum intensity of the processed dataset. This procedure enhances localized peak-like scattering features and reduces broad background variations; however, it is also an aggressive preprocessing step that may remove weak yet potentially informative low-intensity scattering features.

In the experimental analysis that follows, we examine both the baseline experimental preprocessing and this more aggressive refinement based on mean subtraction and zero clipping, allowing the effect of preprocessing choice on latent-space alignment to be assessed explicitly.

% ============================================================
\section{VAE architecture and hyperparameter selection}
\label{sec:vae_hyperparam_selection}

% ------------------------------------------------------------
\subsection{Architecture and training}

A known failure mode in VAEs is posterior collapse, where the encoder output becomes overly regularized and carries limited information about $x$. To reduce premature regularization and stabilize training on diffraction images, we employ a $\beta$-warmup schedule in which $\beta$ is set to zero for the first 150 epochs and then increased linearly to its target value. This strategy encourages the model to first learn accurate reconstructions (capturing sharp diffraction features) and only later enforce the latent-space prior, improving training robustness and preserving fine structural detail \cite{sonderby2016ladder, bowman2016generating}.

\begin{figure}[!ht]
  \centering
  \includegraphics[width=0.8\linewidth]{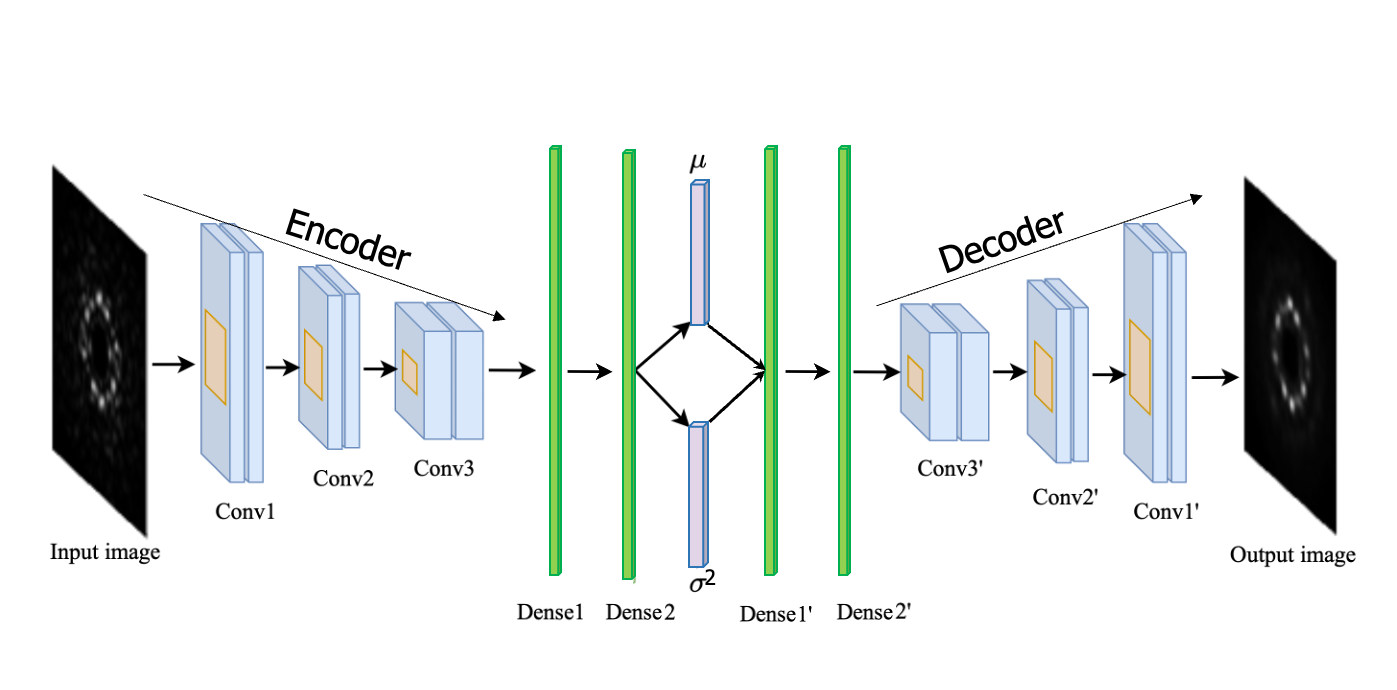}
  \caption{Convolutional $\beta$-VAE architecture used in this work. The encoder maps a diffraction image $x$ to $(\mu,\log\sigma^{2})$ defining $q_{\phi}(z|x)$, and a latent sample $z$ is obtained via reparameterization. The decoder reconstructs $\hat{x}=p_{\theta}(x|z)$.}
  \label{fig:vae}
\end{figure}

The VAE architecture in Figure~\ref{fig:vae} and training parameters were selected through a development-stage grid search, summarized in Table~\ref{tab:vae_hyperparam_sweep}. The sweep was designed to identify a compact latent representation that preserves the dominant nanodiffraction features without introducing unnecessary model capacity. Because the latent dimensionality $d_z$ directly controls the information bottleneck, it was treated as the primary model selection variable, while the remaining architectural parameters were used to evaluate the robustness of this choice across moderate variations in network capacity.

\begin{table}[!ht]
\centering
\caption{Explored VAE architectural and training hyperparameters. Bold values indicate the configuration selected for the final evaluation stage.}
\label{tab:vae_hyperparam_sweep}
\begin{tabular}{ll}
\hline
\textbf{Parameter} & \textbf{Values explored} \\
\hline
Latent dimensionality ($d_z$) & $\{4, 8, 16, \textbf{32}, 64, 128\}$ \\
Encoder/decoder depth & $\{2, \textbf{3}, 4, 5, 6\}$ convolutional blocks \\
Number of filters & $\{2, 4, \textbf{8}, 16\}$ channels per convolutional layer \\
Number of dense layers & $\{\textbf{2}, 3\}$ following convolutional layers \\
Dimension of dense layers & $\{64, \textbf{128}, 256\}$ \\
Final $\beta$ value & $\{0.1, 0.5, \textbf{1.0}\}$ \\
Warmup duration & $\{50, 100, \textbf{150}\}$ epochs \\
Learning rate & $\{10^{-4}, \mathbf{10^{-3}}\}$ \\
Batch size & $\{64, \textbf{128}, 256\}$ \\
\hline
\end{tabular}
\end{table}

\begin{figure}[!ht]
  \centering
  \includegraphics[width=0.99\linewidth]{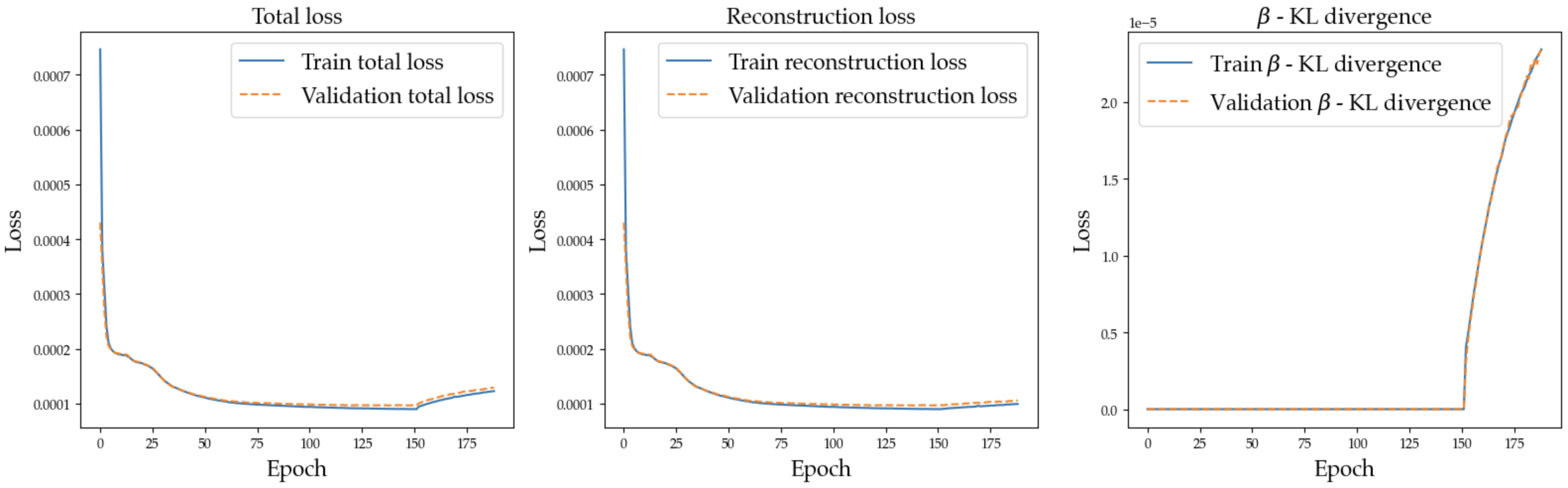}
  \caption{Training and validation loss curves for the selected VAE configuration, separated into total loss, reconstruction loss, and KL regularization. Reconstruction loss decreases rapidly during the early training phase, then increases slightly as the KL term becomes more active after warmup. The close tracking of training and validation curves indicates stable optimization and no strong evidence of overfitting within the training set.}
  \label{fig:lossplot}
\end{figure}

Model convergence and the effect of regularization were assessed from the training curves in Figure~\ref{fig:lossplot}. During the early reconstruction-dominated phase, both training and validation reconstruction losses decrease rapidly and then approach a plateau. After the warmup period, the KL regularization term becomes more active, and the reconstruction loss shows a slight late-epoch increase. This behavior is expected for a regularized VAE: stronger latent regularization limits how much image-specific information can be encoded, so a small increase in reconstruction error is the cost of enforcing a smoother and more structured latent space. The close agreement between the training and validation curves indicates that this trade-off occurs similarly on the validation split, with no strong evidence of overfitting or unstable optimization.

% ------------------------------------------------------------
\subsection{Hyperparameter selection and reconstruction performance}

Reconstruction performance was then evaluated on three image populations: the training split of the \textit{training set}, consisting of QR10 and QR12 images used for weight updates; the validation split, also drawn from QR10 and QR12 but excluded from training; and the \textit{unseen-QR test set} containing QR11 and QR13 images that were absent from model development. This partition separates the ordinary train--validation generalization gap from the additional reconstruction cost associated with quench-rate conditions not seen during model selection.

\begin{figure}[!htbp]
  \centering
  \includegraphics[width=0.7\linewidth]{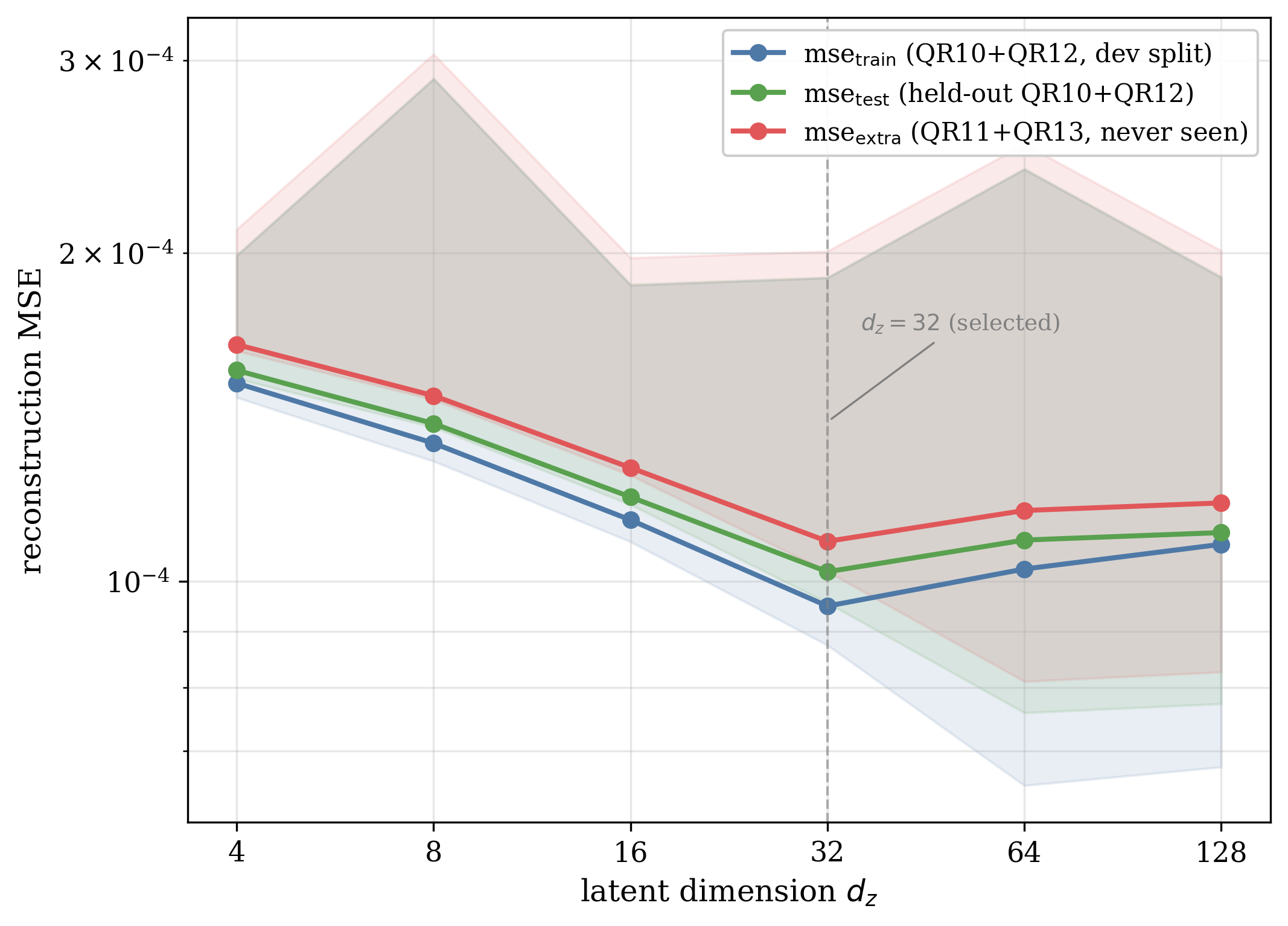}
  \caption{Grid search reconstruction performance as a function of latent dimension $d_z$ for three image populations: $\mathrm{MSE}_{\mathrm{train}}$ on the QR10 and QR12 training split, $\mathrm{MSE}_{\mathrm{test}}$ on the QR10 and QR12 validation split, and $\mathrm{MSE}_{\mathrm{extra}}$ on QR11 and QR13 images that were absent from model development. Solid lines and markers show the median MSE across the sampled non-latent architectural choices at each $d_z$; shaded bands show the corresponding range across those choices. The dashed vertical line marks the selected value, $d_z=32$.}
  \label{fig:gridsearch}
\end{figure}

Figure~\ref{fig:gridsearch} summarizes reconstruction MSE across the grid as a function of $d_z$. For each latent dimension, the solid markers show the median MSE across the sampled non-latent architectural choices, while the shaded bands show the spread across those choices. Across the sweep, the reconstruction errors follow the expected ordering
$\mathrm{MSE}_{\mathrm{train}} < \mathrm{MSE}_{\mathrm{test}} < \mathrm{MSE}_{\mathrm{extra}}$.
The gap between the training and validation splits reflects ordinary generalization error, whereas the additional increase on QR11 and QR13 indicates that unseen quench-rate conditions are modestly harder to reconstruct. Importantly, the unseen-QR test set remains close in absolute MSE to the \textit{validation split}, suggesting that the VAE generalizes reasonably beyond the quench rates used for model development.

The dependence on $d_z$ shows a clear compression--fidelity trade-off. Increasing the latent dimension from $d_z=4$ to $d_z=32$ substantially reduces reconstruction error for all three image populations, indicating that very small latent spaces overcompress the nanodiffraction patterns. Beyond $d_z=32$, however, the median MSE no longer improves and instead increases slightly for \(d_z=64\) and \(128\). Although the best individual high-capacity models can achieve lower MSE than the best model at \(d_z=32\), this improvement is not robust across the sampled architectures. We therefore selected \(d_z=32\) as the practical knee of the grid search: it captures most of the reconstruction benefit from increasing latent capacity, avoids the less stable behavior observed at larger latent dimensions, and preserves a compact representation for downstream interpretation.

The selected non-latent architecture was kept moderate in capacity so that the trend with \(d_z\) would not be dominated by excessive encoder or decoder complexity. The final encoder and decoder use three convolutional blocks with 8 filters per layer, followed by two fully connected layers of width 128. In the encoder, stride-2 convolutions reduce the input from \(256 \times 256\) to \(128 \times 128\), \(64 \times 64\), and finally \(32 \times 32\) before flattening and projection into the latent distribution. The dense width was chosen to remain larger than the selected latent dimension, so that the saturation near \(d_z=32\) is not simply caused by an upstream dense layer bottleneck.

Overall, the grid search supports two conclusions. First, \(d_z=32\) provides a compact and stable representation with near-plateau reconstruction fidelity. Second, QR11 and QR13 images show a small but consistent reconstruction excess relative to the QR10 and QR12 validation split, confirming that the extra quench rates are somewhat more challenging while remaining within the reconstruction regime learned from the \textit{training} set. We therefore use the bolded configuration in Table~\ref{tab:vae_hyperparam_sweep} for the final VAE analysis.

% ============================================================
\section{VAE analysis on the training set}

% ------------------------------------------------------------
\subsection{Reconstruction and latent-space organization}

As a baseline, we first explore the performance of the VAE on the training set. Figure~3(a) of the main manuscript compares representative input diffraction patterns and their VAE reconstructions for QR10 and QR12 on the training set. The reconstructions preserve the dominant, physically meaningful scattering signatures, including the radii of the primary rings, the ring envelope, and the locations of the strongest intensity maxima along the ring. At the same time, the VAE suppresses fine-scale, spatially irregular fluctuations in the background and within the diffuse halo. This denoising-like behavior is expected for a probabilistic latent-variable model trained to minimize the loss in Eq.~(1) of the main manuscript, since the decoder is encouraged to retain reproducible structure while averaging out stochastic, image-specific variations. Overall, the close agreement in ring positions and salient intensity modulation indicates that the learned latent code captures the key diffraction morphology relevant to structural differences, rather than memorizing incidental pixel-level noise. 

Following the latent-vector aggregation procedure described in the main manuscript, the 10{,}000 diffraction images in the training set are represented by 100 model-level latent embeddings, corresponding to 50 glass models each from QR10 and QR12.

\begin{figure}[ht!]
  \centering
  \includegraphics[width=0.85\linewidth]{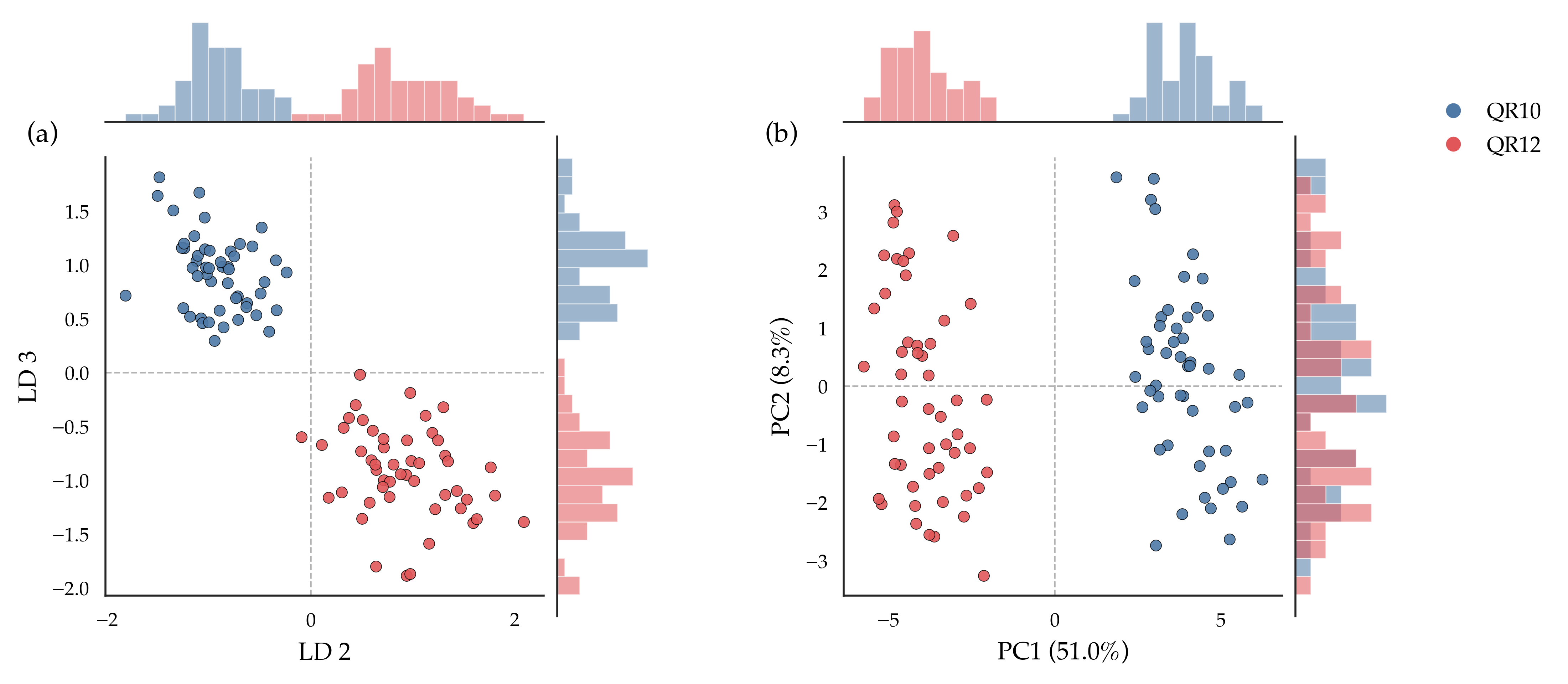}
  \caption{Model-level latent-space organization for the \textit{training set}. Each point corresponds to one glass model, represented by the mean of the encoder posterior means $\mu(x_{s,i})$ across its 100 diffraction images. (a) Two-dimensional projection onto the two most discriminative latent dimensions (LD2, LD3) with marginal distributions, showing separation between QR10 and QR12. (b) First two principal components of the aggregated latent vectors, showing clear separation in the first principal component.}
  \label{fig:latent_qr10_qr12}
\end{figure}

Figure~\ref{fig:latent_qr10_qr12} summarizes the model-level embeddings obtained by averaging the image-level latent representations within each glass model. The two-dimensional projection onto latent dimensions LD2 and LD3 with marginal distributions (Figure~\ref{fig:latent_qr10_qr12}(a)) shows clearly separated QR10 and QR12 clusters. These are the two latent dimensions with the smallest adjusted $p$-values for the QR10--QR12 differences, identified using two-sided, per-dimension Mann--Whitney U tests with Benjamini--Hochberg false-discovery-rate correction at a significance level of 0.01. Next, we perform principal component analysis (PCA) on the aggregated latent vectors $\{\bar{z}_s\}$ and show that the first principal component clearly separates the points into QR-dependent groupings (Figure~\ref{fig:latent_qr10_qr12}(b)). Since QR is never provided to the VAE during training, the observed separation indicates that the learned latent space encodes systematic, quench-rate-dependent differences in diffraction morphology that are not distinguished by the conventional statistical measures of Section~\ref{sec:conventional_stats}, yielding a compact representation that facilitates downstream physical interpretation beyond image reconstruction.

% ------------------------------------------------------------
\subsection{Principal component traversal}
\begin{figure}[ht!]
  \centering
  \includegraphics[width=\linewidth]{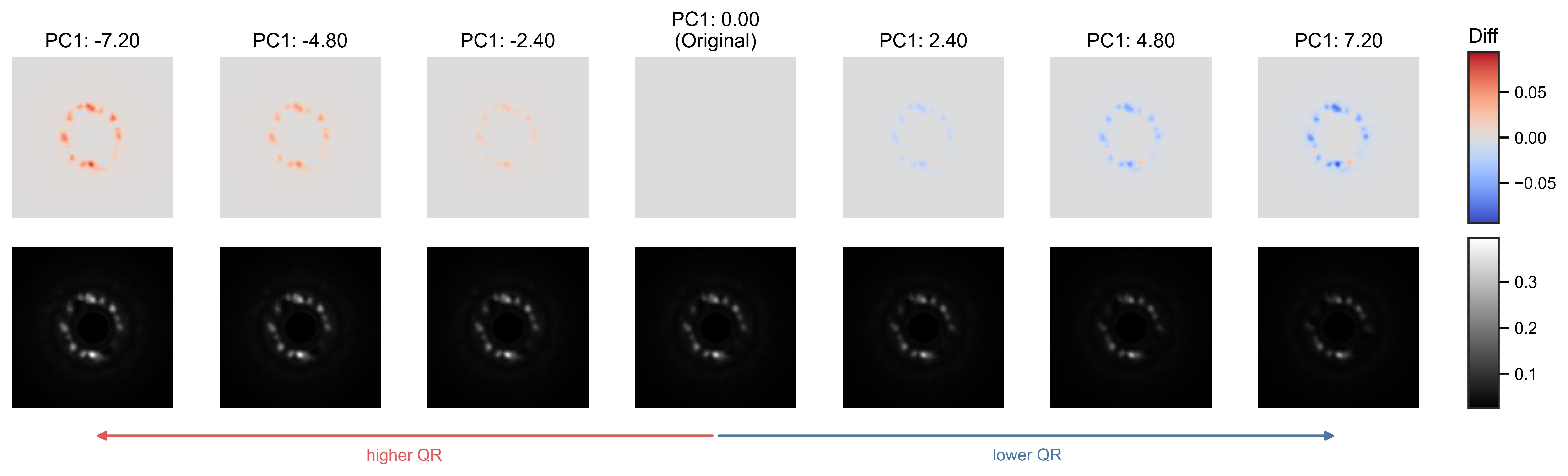}  
  \caption{Latent traversal along PC1 of the model-level embeddings and the corresponding decoded reconstructions. Moving along PC1 produces smooth, systematic changes in the reconstructed diffraction morphology, consistent with a continuous diffraction-morphology axis along which the training-set quench rates are arranged. We therefore interpret PC1 as a coordinate that visually resembles the QR-dependent variation observed in the training set, rather than as a direct causal encoding of the cooling rate itself.}
  \label{fig:PCA2reconImg}
\end{figure}

Figure~\ref{fig:PCA2reconImg} provides an interpretable link between the dominant latent-space variation and diffraction morphology by decoding a controlled traversal along the first principal component of the model-level embedding (PC1). In the present PCA orientation, higher PC1 values are associated with the lower quench rate, whereas lower PC1 values are associated with the higher quench rate. Moving along PC1 produces smooth, systematic changes in the localized intensity distribution along the primary diffraction ring, demonstrating that PC1 captures a QR-dependent mode of diffraction morphology. Because the sign of a PCA component is arbitrary, we interpret the progression along PC1 rather than its absolute sign.

% ============================================================
\section{Conventional statistical analysis of the simulated metallic glasses}
\label{sec:conventional_stats}

We begin by employing standard statistical methods to characterize the structure of the simulated metallic glasses, summarized in Figures~5 and 6 of the main manuscript. 

% ------------------------------------------------------------
\subsection{Radial variance analysis}

\begin{figure}[!ht]
  \centering
  \includegraphics[width=0.6\linewidth]{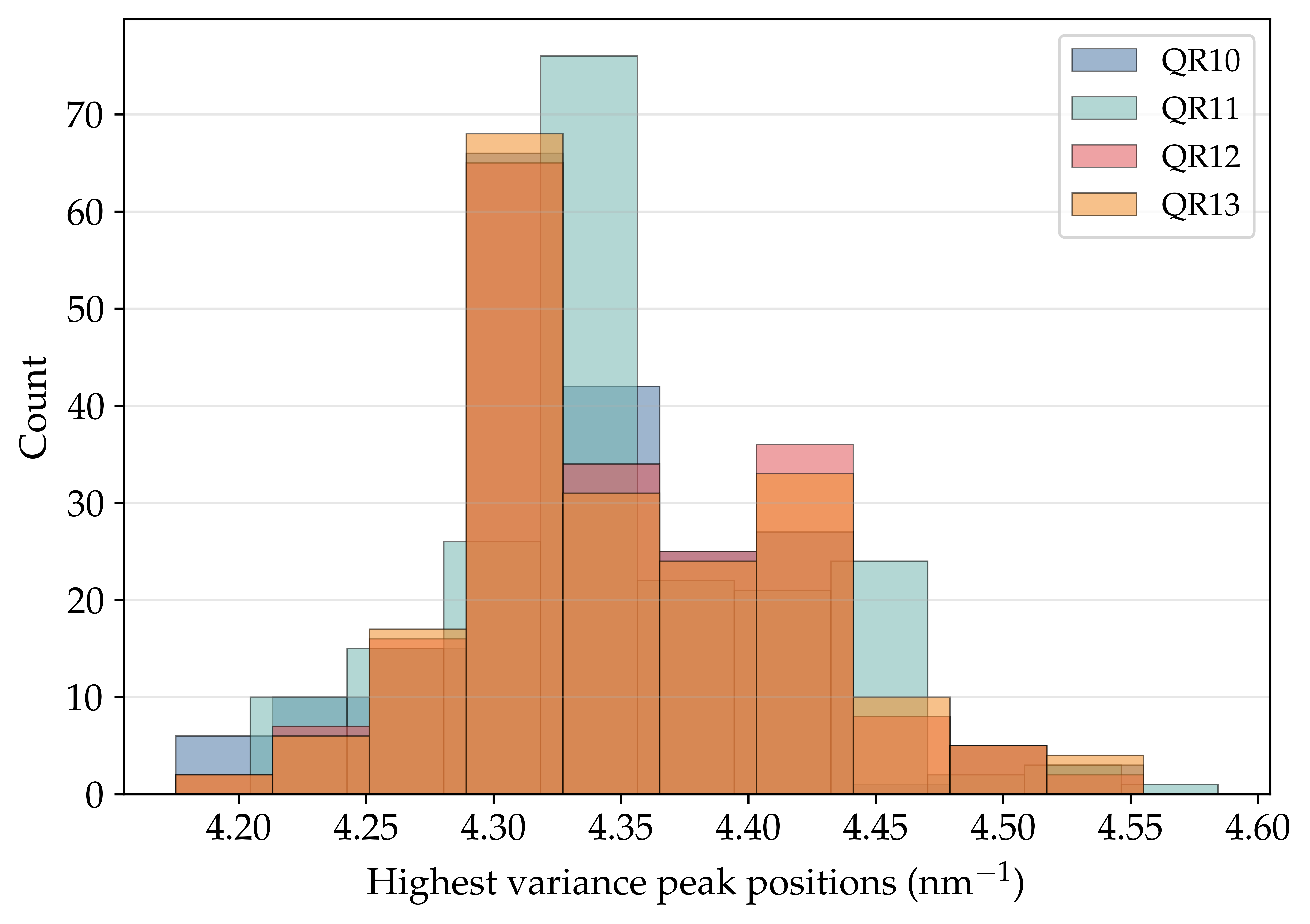}
  \caption{Distributions of the radial position of the highest variance peak for the 200 simulated Cu$_{64}$Zr$_{36}$ glass models at each quench rate (QR10--QR13). The substantial overlap among the four distributions indicates that the peak position alone provides limited discrimination among the different quench-rate conditions.}
  \label{fig:variance_analysis}
\end{figure}

We examine whether the radial variance of the simulated nanodiffraction patterns provides a conventional signature of quench rate. The chosen imaging conditions closely follow prior nanodiffraction and FEM studies of Cu--Zr metallic glasses, where the first diffuse ring and, to a lesser extent, the second diffuse ring are shown to be sensitive to changes in the icosahedral MRO and its connectivity \cite{liu2013systematic,hwang2011variable}. As shown in Figure~6(a) of the main manuscript, the variance profiles exhibit nearly identical characteristic peaks across all four QRs, with the dominant peak near $4.36~\mathrm{nm}^{-1}$. Furthermore, Figure~\ref{fig:variance_analysis} shows substantial overlap in the distributions of the radial position of the highest variance peak across all four QRs. This suggests that radial peak positions alone provide limited discrimination among the different quench-rate conditions. Instead, the subsequent analyses test whether the VAE-learned representations can exploit the full two-dimensional diffraction morphology, including ring width, azimuthal modulation, localized intensity maxima, and correlated variations across scattering-vector magnitude and azimuth, that a single radial summary cannot resolve.

% ------------------------------------------------------------
\subsection{Rotational symmetry coefficients}
Figure~6(b)--(d) of the main manuscript shows the 2-, 6-, and 10-fold rotational symmetry coefficients from the full set of 20{,}000 diffraction images per QR. In all four QRs, the 2-fold coefficient exhibits a broad distribution with nearly identical means of approximately 0.38, while the 6-fold and 10-fold coefficients are positively skewed, with nearly identical means near zero. This indicates that the nanodiffraction patterns do not contain strong 6- and 10-fold symmetry. Following Huang \textit{et al.}~\cite{huang2022correlation}, we also note that negative values of symmetry coefficients do not convey straightforward structural information. 

Although variance and symmetry coefficients offer physically interpretable measures of MRO, their insensitivity to the quench rate here motivates the use of data-driven representations that can integrate information distributed across the magnitude of the scattering vector and the azimuthal intensity modulations to resolve more subtle structural differences.

% ============================================================
\section{Linking latent representations to diffraction statistics and potential energy}

% ------------------------------------------------------------
\subsection{Linear regression}

To relate the latent representation to the glass energetics, we fit an ordinary least squares (OLS) regression model from the model-averaged latent vector $\bar{z}_s$ to the corresponding model PE. We use a linear model for two reasons. First, the latent-space projections exhibit an approximately one-dimensional, monotonic ordering with quench rate, suggesting that a substantial fraction of the relevant variation is captured along a low-complexity direction. Second, OLS provides a transparent baseline for assessing the predictive content of the latent variables without introducing the additional complexity of a neural network regressor. The corresponding prediction results are presented in Figure~7 of the main manuscript.

% ------------------------------------------------------------
\subsection{Predictive neural network}

The aim of this section is to evaluate whether the VAE latent representation provides a faithful low-dimensional description of structural signatures that can be directly derived from the diffraction images, as well as global energetic information that may be indirectly encoded in these images. For the direct structural signatures, we focus on the 2-fold, 6-fold, and 10-fold symmetry coefficients. Recall from Figure~6 of the main manuscript that these coefficients are not sufficiently descriptive to distinguish between glasses at different QRs. Nonetheless, this information should be encoded in the latent representation of each diffraction image. For each diffraction pattern, the trained VAE produces a $d_z=32$-dimensional latent vector.

Since the symmetry coefficients characterize individual diffraction patterns, whereas the average potential energy per atom characterizes the entire glass model, we consider two separate prediction tasks. To ensure consistency in the interpretation of the latent directions across both tasks, PCA is fitted to the individual latent vectors in the training set of the symmetry prediction network. We retain the first 15 PCs, which explain 76.46\% of the total variance in this training set.

For symmetry prediction, the individual latent vectors of all 80,000 simulated diffraction patterns are projected onto these 15 PCs. For PE prediction, the same PC representations are averaged over the 100 diffraction patterns associated with each glass model, yielding 800 model-level PC representations across the four QRs. This ensures that both prediction tasks use the same underlying PCA directions, allowing their relative importance to be compared through the subsequent SHAP analysis.

Two separate feedforward neural networks are trained to predict the rotational symmetry coefficients and the model-averaged PE, respectively. The symmetry prediction network takes the 15-dimensional PC representation of an individual diffraction pattern as input and predicts the three rotational symmetry coefficients:
\begin{equation}
\widehat{\mathbf{S}}(\mathbf{x}_{\mathrm{SC}})=
\begin{bmatrix}
\widehat{S}(2;\mathbf{x}_{\mathrm{SC}})\\
\widehat{S}(6;\mathbf{x}_{\mathrm{SC}})\\
\widehat{S}(10;\mathbf{x}_{\mathrm{SC}})
\end{bmatrix}
=f_{\theta_{\mathrm{SC}}}(\mathbf{x}_{\mathrm{SC}}),
\label{eq:predictive_nn_sc}
\end{equation}
where $\mathbf{x}_{\mathrm{SC}}$ denotes the PC representation of an individual VAE latent vector.

For PE prediction, the individual latent vectors are first projected onto the same PCA basis used for symmetry prediction. The resulting PC representations are then averaged over the 100 diffraction patterns associated with each glass model:
\begin{equation}
\mathbf{x}_{\mathrm{PE},s}
=\frac{1}{100}\sum_{i=1}^{100}
\mathbf{x}_{\mathrm{SC},s,i},
\end{equation}
where $s$ denotes the glass model and $i$ indexes its individual diffraction patterns. The corresponding neural network is defined as
\begin{equation}
\widehat{PE}(\mathbf{x}_{\mathrm{PE},s})
=f_{\theta_{\mathrm{PE}}}(\mathbf{x}_{\mathrm{PE},s}),
\label{eq:predictive_nn_pe}
\end{equation}
where $\mathbf{x}_{\mathrm{PE},s}$ denotes the 15-dimensional model-averaged PC representation. The prediction target is the bulk potential energy per atom of the corresponding glass model.

The symmetry prediction network consists of four fully connected hidden layers with 128, 64, 32, and 16 neurons, followed by a linear three-neuron output layer. The PE prediction network consists of three fully connected hidden layers with 16, 8, and 8 neurons, followed by a linear single-neuron output layer. Both networks use ReLU activations in the hidden layers, with $L_2$ regularization coefficients of $10^{-3}$ and $5\times10^{-2}$ for the symmetry and PE networks, respectively.

For each prediction task, 20\% of the data are reserved for testing, and the remaining data are further divided into training and validation sets in an 80:20 ratio, resulting in an overall 64:16:20 partition. The data are partitioned at the diffraction-image level for symmetry prediction and at the glass-model level for PE prediction. The PCA transformation fitted to the symmetry training set is used for both prediction tasks. Following the PCA transformation and, where applicable, aggregation, the PC scores and prediction targets are standardized independently for each task using the corresponding training-set mean and standard deviation. The same standardization parameters are applied to the respective validation and test sets.

Both networks are trained by minimizing the mean squared error using the Adam optimizer. The initial learning rates are $10^{-3}$ and $5\times10^{-4}$, with batch sizes of 256 and 32 for the symmetry and PE networks, respectively. Training is performed for a maximum of 500 epochs, with early stopping based on the validation MSE using a patience of 20 epochs and restoration of the best-performing weights. The learning rate is reduced by a factor of 0.5 when the validation MSE fails to improve for five consecutive epochs, with a minimum learning rate of $10^{-6}$.

\begin{figure}[!ht]
  \centering
  \includegraphics[width=0.90\linewidth]{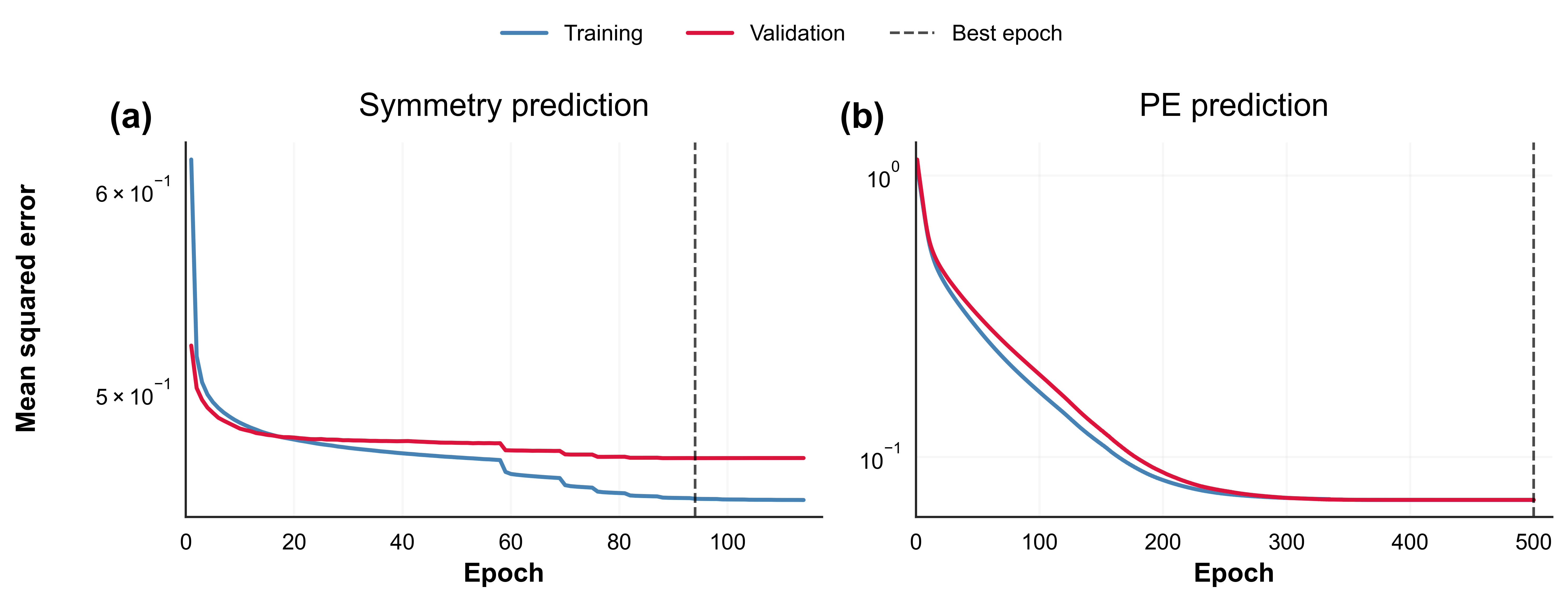}
  \caption{Training and validation mean squared error (MSE) histories for the two neural networks used to predict (a) the 2-fold, 6-fold, and 10-fold rotational symmetry coefficients from individual diffraction-image PC representations and (b) the potential energy per atom from model-averaged PC representations. The MSE is computed on standardized prediction targets. The vertical dashed lines indicate the epochs corresponding to the minimum validation MSE.}
  \label{fig:nn_loss_sc}
\end{figure}

Figure~\ref{fig:nn_loss_sc} shows the training and validation MSE histories for both networks. The losses decrease rapidly during the initial training epochs and subsequently approach stable plateaus, with relatively small differences between the training and validation errors.

\begin{figure}[!ht]
  \centering
  \includegraphics[width=0.95\linewidth]{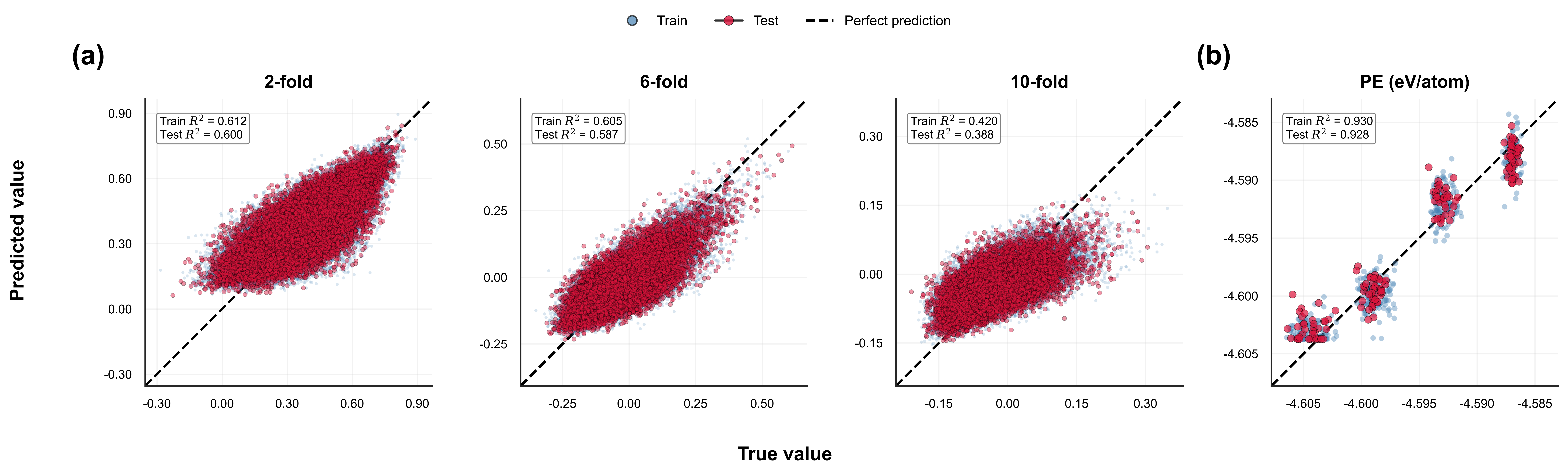}
  \caption{Neural network predictions from the shared VAE--PCA representation of simulated nanodiffraction patterns. (a) Image-level predictions of the 2-fold, 6-fold, and 10-fold rotational symmetry coefficients using individual PC representations. (b) Model-level predictions of the average potential energy per atom using PC representations averaged over the 100 diffraction patterns associated with each glass model. Both prediction tasks use the same PCA basis. Blue and red points correspond to the training and test sets, respectively. The dashed lines indicate perfect prediction.}
  \label{fig:nn_symm_pred}
\end{figure}

Figure~\ref{fig:nn_symm_pred}(a) compares the predicted and true symmetry coefficients for both the training and test sets. The network achieves consistent generalization performance for the 2-fold and 6-fold coefficients, with test $R^2$ values of 0.600 and 0.587, respectively, indicating that the latent-space PCs contain substantial information about two-fold and six-fold orientational order. Higher accuracy is not expected because individual symmetry coefficients are very noisy (see Figure~6(b)--(d) of the main manuscript) and highly sensitive to small intensity fluctuations that are not captured by the compact VAE representation. Predicting the 10-fold coefficient is even more challenging (test $R^2 = 0.388$), as it is even more sensitive to finer angular structure and weaker signal components in the diffraction patterns, with a visibly broader scatter about the diagonal line. Increasing the latent dimension $d_z$ and thus retaining more information from the diffraction images would be expected to improve the 10-fold prediction, but we use $d_z=32$ here as a practical compromise between reconstruction fidelity, model complexity, and interpretability.

Next, the neural network predicts the average model-level PE, which provides a convenient thermodynamic descriptor of the inherent structural state of the glass that cannot be directly measured from the diffraction images. It varies systematically with quench history (see Figure~5(a) of the main manuscript) and reflects changes in local packing efficiency and medium-range order that also influence diffraction contrast. While diffraction images are not direct measurements of energy, both PE and the diffraction image are governed by the underlying atomic structure, motivating PE as an interpretable target for assessing whether the VAE embedding captures physically meaningful structure rather than purely visual similarity. 

For each glass model, the PC representations of its 100 diffraction patterns are averaged before being passed to the PE prediction network. Figure~\ref{fig:nn_symm_pred}(b) shows that the VAE latent representation is a strong predictor of average model PE, with the neural network achieving $R^2$ values of 0.930 and 0.928 on the training and test sets, respectively. The comparable performance suggests that the model-averaged representation retains substantial information associated with PE and supports prediction for glass models not used during regression training. 

% ============================================================
\section{Interpretability of the latent representation}
\label{subsec:vae_interpretation}

% ------------------------------------------------------------
\subsection{SHAP analysis}

To help interpret the latent representation, we perform a SHAP (SHapley Additive exPlanations) analysis for each of the symmetry coefficients and the average PE using the 15 PC inputs to the neural network~\cite{lundberg2017unified}. SHAP quantifies how much each input (PC) contributes to the prediction by comparing the model output with and without that input, averaged over different combinations of the remaining inputs. Since both predictors are feedforward neural networks, we compute SHAP values using the SHAP package's \texttt{DeepExplainer}~\cite{lundberg2017unified}, which uses the DeepLIFT algorithm (Deep Learning Important FeaTures)~\cite{shrikumar2017learning}. It assigns feature contributions that are estimated by propagating attribution scores through the network using approximation rules related to SHAP values, which rely on the assumptions that the input features are independent and that the deep model is locally approximately linear~\cite{lundberg2017unified}. The PC inputs are standardized independently for each prediction task, while retaining a common PCA basis to facilitate comparison of feature importance across the predicted quantities.

The SHAP analyses are performed independently for the PE and symmetry prediction networks using the shared PCA basis. For each network, 200 training observations are used as the background dataset. SHAP values are computed for all 160 test glass models for PE prediction and for 2,000 test diffraction patterns for symmetry prediction.

For a target $r\in\{PE,S(2),S(6),S(10)\}$ and a PC input $\mathbf{x}$, SHAP yields values $\{\phi_i^{(r)}(\mathbf{x})\}_{i=1}^{15}$ such that
\begin{equation}
\widehat{y}^{(r)}(\mathbf{x})=
\phi_0^{(r)}+\sum_{i=1}^{15}\phi_i^{(r)}(\mathbf{x}),
\label{eq:shap_decomposition}
\end{equation}
where $\phi_0^{(r)}$ is the baseline prediction of the model and $\phi_i^{(r)}(\mathbf{x})$ measures how much PC$_i$ pushes the prediction up or down for the corresponding diffraction pattern or glass model, depending on the prediction target. Positive SHAP values increase the prediction relative to the baseline, while negative SHAP values decrease it. The global importance of PC$_i$ for target $r$ was quantified using the normalized mean absolute attribution,
\begin{equation}
w_i^{(r)} =
\frac{\mathbb{E}\!\left[\left|\phi_i^{(r)}\right|\right]}
{\sum_{k=1}^{15}\mathbb{E}\!\left[\left|\phi_k^{(r)}\right|\right]},
\end{equation}
so that the normalized importances sum to one for each predicted quantity.

\begin{figure}[!ht]  \centering\includegraphics[width=\linewidth,height=0.78\textheight,keepaspectratio]{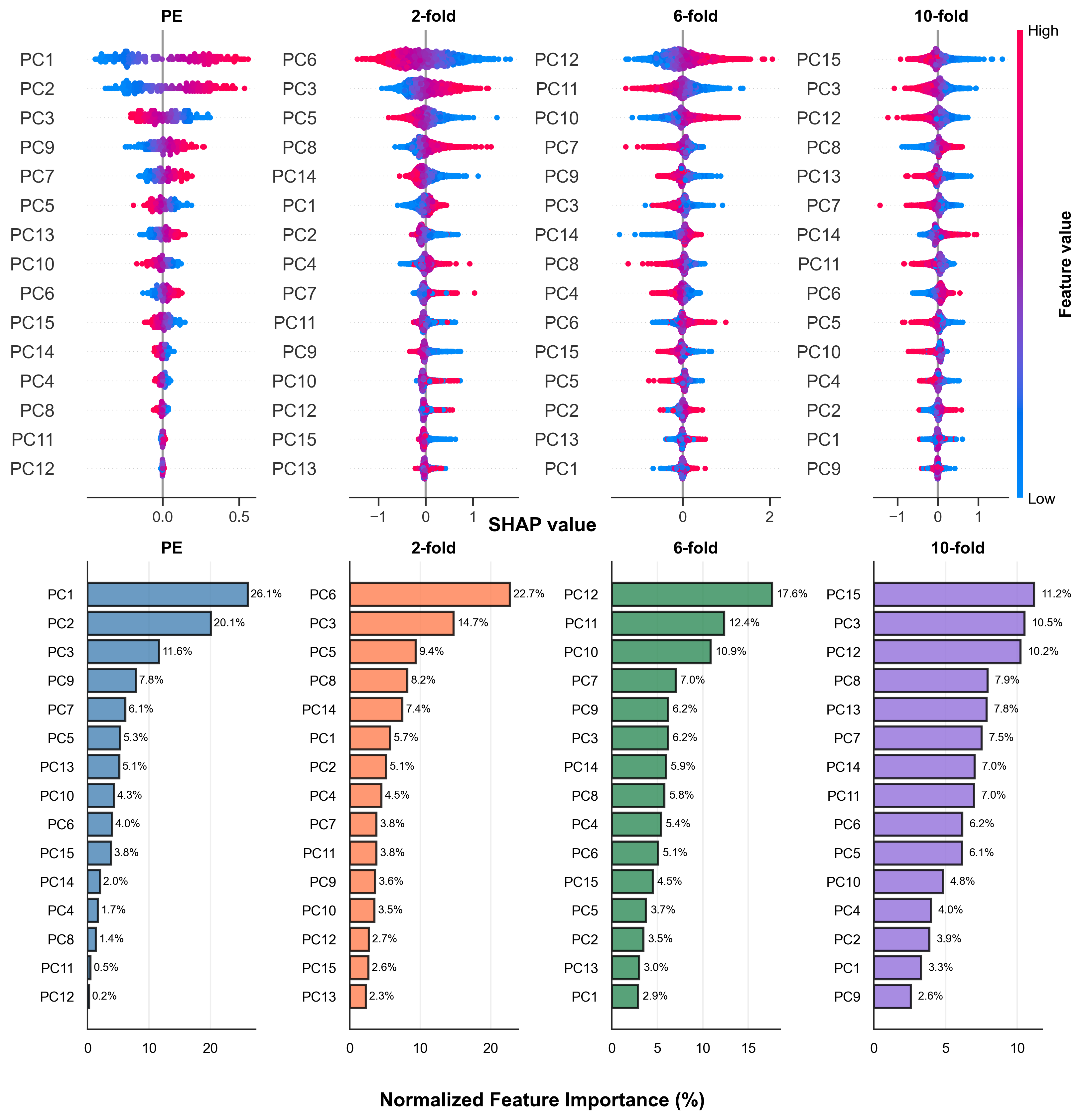}
  \caption{SHAP attribution summaries for neural network predictions of PE and the 2-fold, 6-fold, and 10-fold rotational symmetry coefficients using a shared PCA basis (PC1--PC15). Top row: beeswarm plots showing the distribution of SHAP values across glass models for PE prediction and individual diffraction patterns for symmetry prediction, with point color indicating the standardized PC score. Bottom row: mean absolute SHAP values per PC, normalized to sum to 100\% within each prediction target.}
  \label{fig:shap_symm_combined}
\end{figure}

Figure~\ref{fig:shap_symm_combined} reports SHAP beeswarm summaries in the upper row and the corresponding feature importance rankings for each prediction target in the lower row. The beeswarm plot provides both \emph{importance} and \emph{direction}. Each point corresponds to an individual diffraction pattern for symmetry prediction or a glass model for PE prediction. Its horizontal position represents the SHAP attribution, while its color indicates whether the corresponding standardized PC score is low (blue) or high (red). The bar charts show $w_i^{(r)}$ in percent, allowing the relative importance of the shared PCA directions to be compared across the different prediction targets.

For 2-fold, 6-fold, and 10-fold symmetry coefficient predictions, we see that different PCs have significant influence. The 2-fold coefficient is mainly associated with PC6, PC3, PC5, PC8, and PC14; the 6-fold coefficient with PC12, PC11, PC10, PC7, and PC9; and the 10-fold coefficient with PC15, PC3, PC12, PC8, and PC13. PC6, for example, is the dominant contributor for 2-fold symmetry but has only modest influence on 6- and 10-fold symmetry. As an overall trend, we see that lower-order symmetries tend to be dominated by fewer PCs. That is, there is more rapid decay in the feature importance for 2-fold symmetry than for 6-fold symmetry, and an even less rapid decay for 10-fold symmetry. In other words, higher-order symmetries seem to be influenced by combinations of a larger number of factors. We further see that the factors can influence symmetries in different directions. For example, PC6 and PC3 exhibit opposite directional relationships with the 2-fold prediction. Lower PC6 scores are associated with increased predicted 2-fold symmetry, whereas higher PC3 scores are associated with increased predicted 2-fold symmetry. This indicates that the network uses opposite directions along these two latent modes to encode features relevant to the 2-fold coefficient.

Interestingly, PC1 contributes only modestly to the three symmetry predictions, accounting for 5.7\%, 2.9\%, and 3.3\% of the normalized SHAP importance for the 2-fold, 6-fold, and 10-fold coefficients, respectively, although it explains the largest fraction of variance in the individual-image latent space (23.7\%). In contrast, PC1 is the most important contributor to PE prediction, accounting for 26.1\% of the normalized SHAP importance, followed by PC2 (20.1\%) and PC3 (11.6\%). Together, these three PCs account for 57.8\% of the normalized importance for PE prediction.

Since both prediction tasks use the same PCA basis, these differences suggest that the leading latent directions contain information associated with PE that is not strongly reflected in the conventional rotational symmetry coefficients. In contrast, symmetry prediction relies more heavily on higher PCs that capture subtler, order-dependent variations in the diffraction patterns. These results motivate the investigation of the physical features associated with the SHAP-ranked PCs through decoded latent-space traversals.

% ------------------------------------------------------------
\subsection{SHAP-guided latent-space traversals}

To connect the SHAP-ranked PCs back to diffraction-pattern morphology, we performed simultaneous latent traversals for the five PCs with the largest SHAP importance for each target. Because the sign of a PCA component is arbitrary, the direction of each selected PC was first aligned using the sign of the correlation between the PC score and its SHAP attribution:
\begin{equation}
h_j^{(r)} = \operatorname{sign}\!\left[\operatorname{corr}\!\left(x_j,\phi_j^{(r)}\right)\right].
\end{equation}
Here $h_j^{(r)}=+1$ means that increasing the raw PC score tends to increase the predicted target, whereas $h_j^{(r)}=-1$ means that the raw PC direction is reversed. We then define the signed PC coordinate
\begin{equation}
u_j^{(r)} = h_j^{(r)} x_j .
\end{equation}
For each selected PC, this signed coordinate was standardized using its empirical mean $\bar{u}_j^{(r)}$ and empirical standard deviation $\delta_j^{(r)}$, computed from the model-averaged PC representations for PE prediction and from the individual-image PC representations for symmetry prediction. A shared traversal coordinate $\tau$ was then defined in this standardized space, with $\tau\in[-3,3]$. Along the traversal, each selected PC (component j) was set to
\begin{equation}
x_j^{(r)}(\tau) = h_j^{(r)}\left(\bar{u}_j^{(r)} + \tau\,\delta_j^{(r)}\right),
\end{equation}
while all non-selected PCs were fixed at the PCA mean. Since the PCA scores are centered, the PCA mean corresponds to zero for the remaining coordinates. This z-score normalization is important because different PCs have different variances. Varying all PCs by the same raw amount would overemphasize high-variance PCs and underemphasize low-variance PCs. By varying each selected PC by the same number of empirical standard deviations, the traversal gives each SHAP-ranked direction a comparable displacement. After sign alignment, moving from left to right corresponds to the direction associated with increasingly positive SHAP contributions to the corresponding prediction, independent of the arbitrary raw PCA sign.

Each point along the traversal was mapped back from PCA space to the original VAE latent space using the inverse PCA transformation and then decoded into diffraction-pattern space using the VAE decoder. The center column, $\tau=0$, corresponds to the reference decoded pattern, where the selected PCs are set to their empirical signed means and the remaining PCs are fixed at the PCA mean. The decoded images are shown using a common grayscale intensity range, so that changes in ring sharpness, angular contrast, and peak intensity are comparable across traversal positions.

\begin{figure}[!ht]
    \centering
    \includegraphics[width=\linewidth]{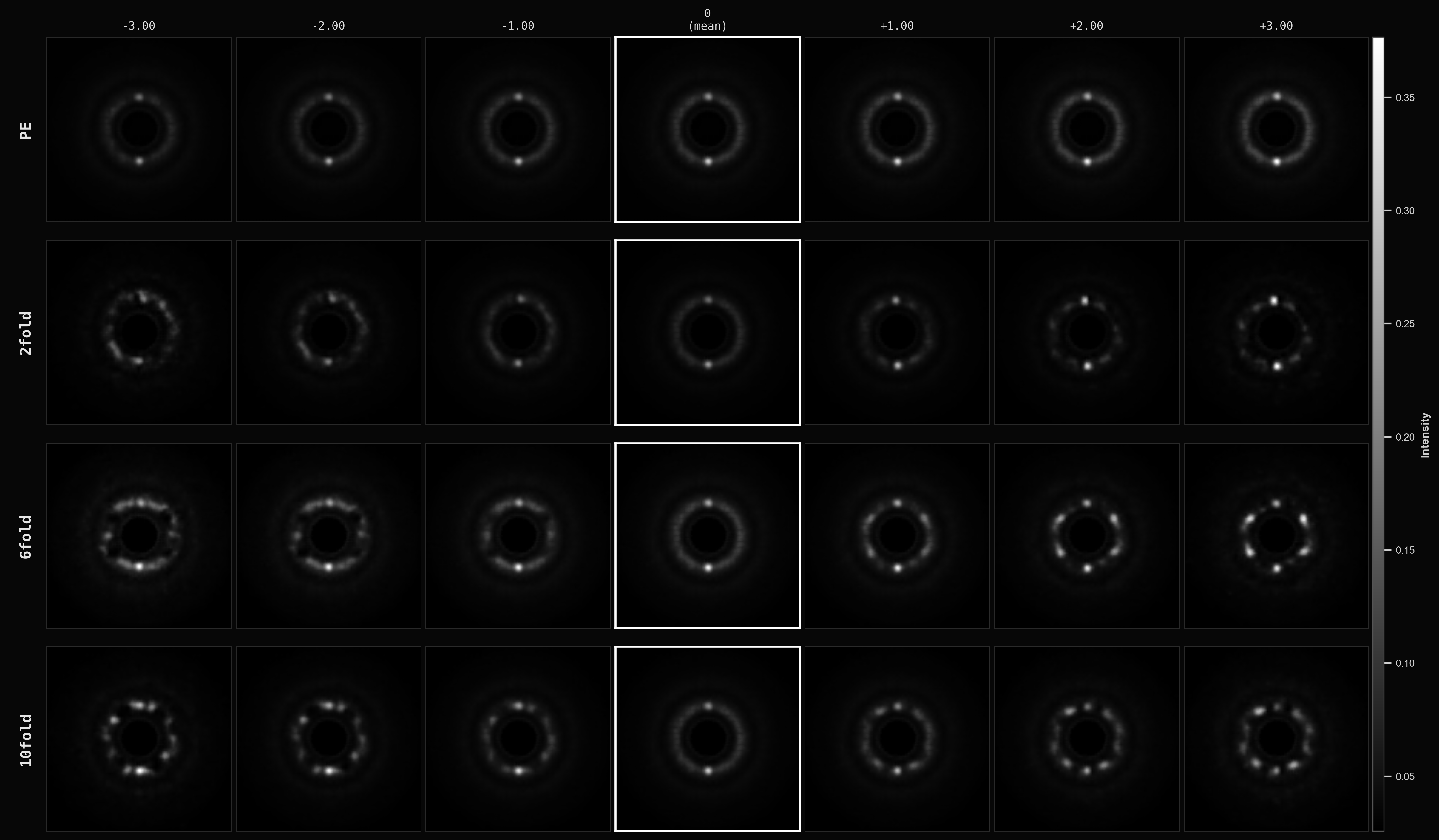}
    \caption{Combined SHAP-ranked latent traversals for neural network predictions of PE and the 2-, 6-, and 10-fold rotational symmetry coefficients using a shared PCA basis. For each target, the five PCs with the largest normalized mean absolute SHAP attributions are selected and their directions are aligned using the sign of the SHAP--PC correlation. The selected PCs are varied simultaneously along a standardized traversal coordinate $\tau\in[-3,3]$, with empirical standard deviations computed from the model-averaged PC representations for PE and individual-image PC representations for symmetry prediction. The central column corresponds to $\tau=0$, and all non-selected PCs are fixed at the PCA mean. PE shows systematic intensity variations along the diffuse ring, whereas the symmetry traversals exhibit more pronounced angular intensity modulations.}
    \label{fig:shap_all_traversals_combined}
\end{figure}

Figure~\ref{fig:shap_all_traversals_combined} shows the decoded patterns obtained from these SHAP-ranked traversals. The PE traversal produces subtle but systematic changes in the intensity distribution along the first diffuse diffraction ring, including the strengthening of approximately diametrically opposed intensity maxima. Unlike the symmetry-coefficient traversals, the PE traversal primarily modifies the intensity of existing scattering features without substantially altering their angular arrangement.

The symmetry-coefficient traversals produce more pronounced changes in the azimuthal intensity distribution. For the 2-fold coefficient, moving toward positive $\tau$ values strengthens the intensity maxima in approximately opposite angular sectors of the ring. For the 6-fold and 10-fold coefficients, the traversals reveal angular intensity modulations consistent with their respective rotational orders. These observations suggest that the shared PCA representation captures both intensity variations associated with PE and angular structural features associated with rotational symmetry. Overall, SHAP provides interpretation of the neural network predictions, while the decoder traversals translate these attributions back into diffraction-pattern space.

% ------------------------------------------------------------
\subsection{Individual principal component traversals}
To visualize the image-space meaning of each PCA direction, each PC was varied individually while all other PCs were fixed at 0. Specifically, the PCA score for PC$i$ was swept linearly from its observed minimum to its observed maximum in the latent dataset, and each point along the traversal was inverse-transformed back to the VAE latent space and decoded. In Figures~\ref{fig:pc1_traversal}--\ref{fig:pc15_traversal}, the top row shows the change in decoded intensity relative to the decoded true mean latent vector. The bottom row shows the corresponding decoded diffraction patterns. The yellow-highlighted column marks the traversal step closest to the zero PC score, but the difference images are always computed relative to the exact decoded mean.

\newcommand{\PCTraversalFigure}[1]{
\begin{figure}[!htbp]
    \centering
    \includegraphics[width=\linewidth,height=0.72\textheight,keepaspectratio]{images/pc_PC#1_mean_anchored_traversal.png}
    \caption{PC#1. The selected PC is swept from its observed minimum to maximum while all other PCs remain fixed at 0. Difference images are referenced to the decoded true mean latent vector.}
    \label{fig:pc#1_traversal}
\end{figure}
}

\PCTraversalFigure{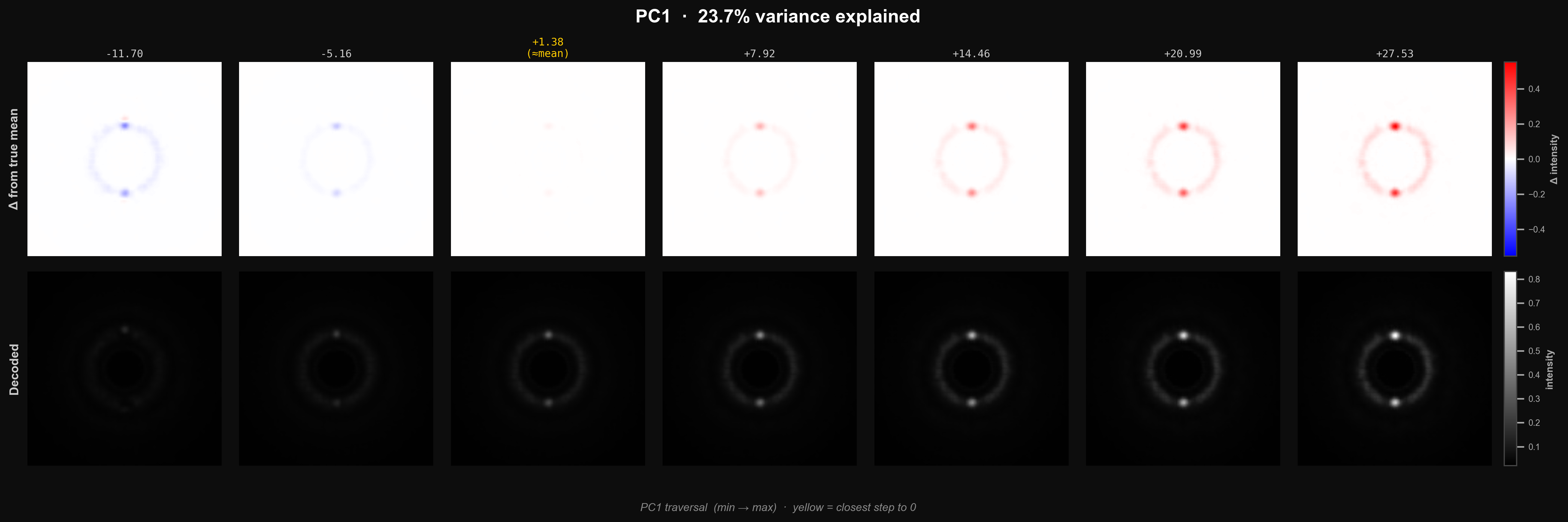}
\PCTraversalFigure{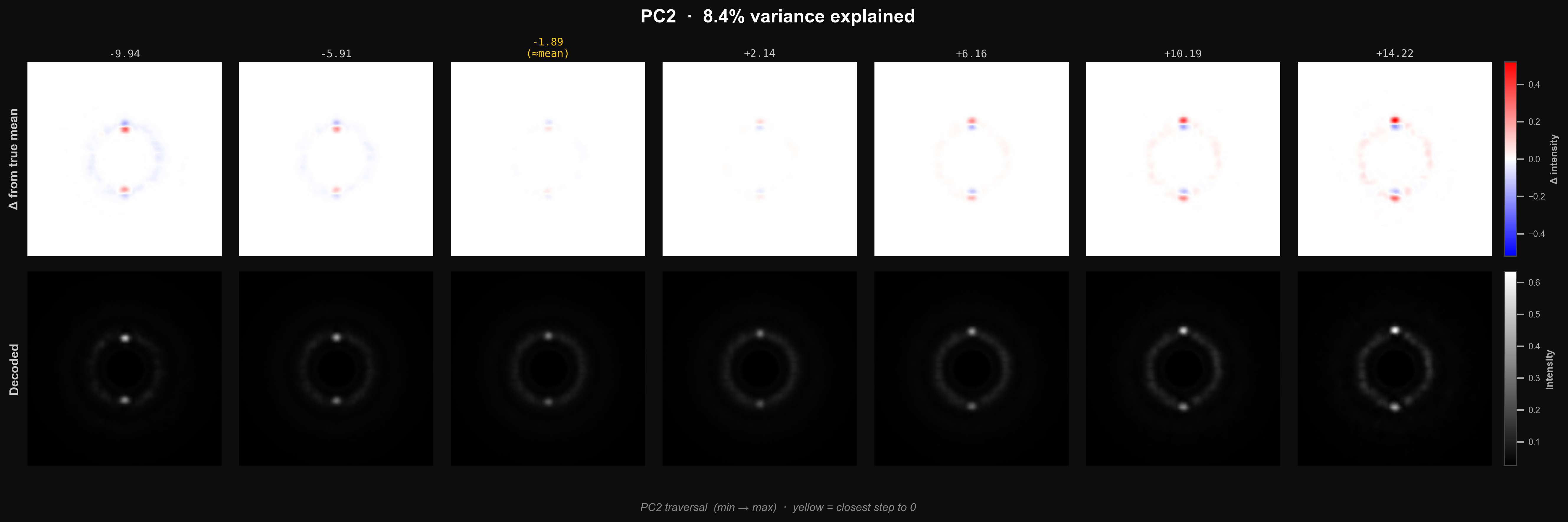}
\PCTraversalFigure{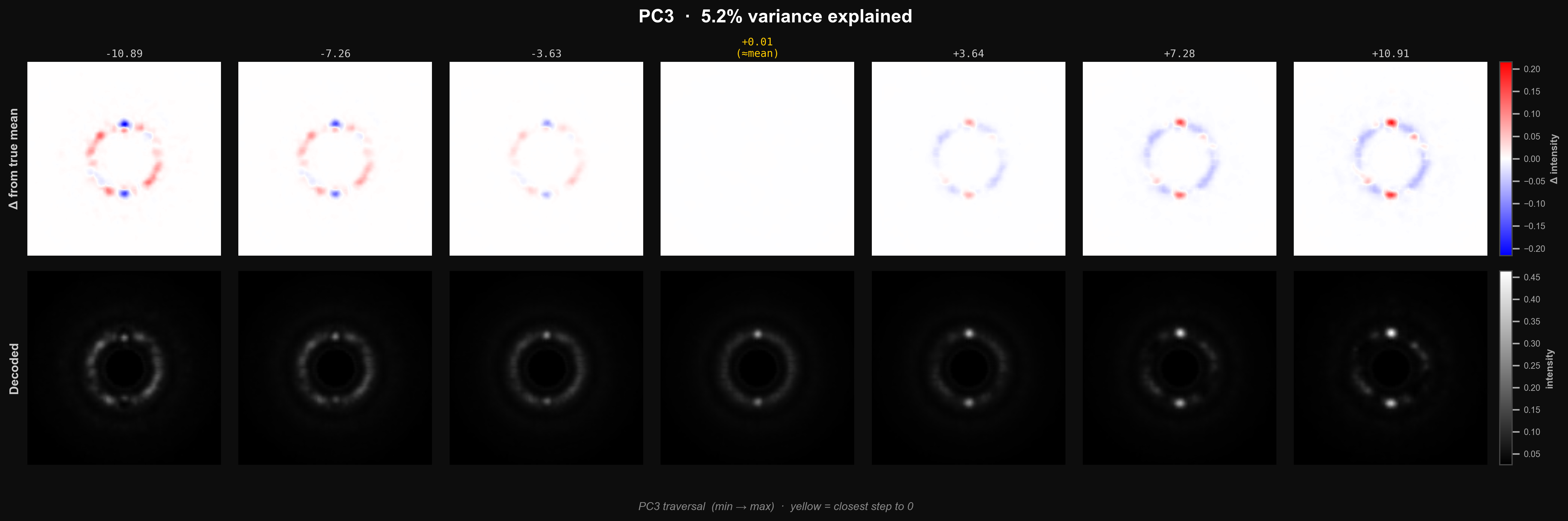}
\PCTraversalFigure{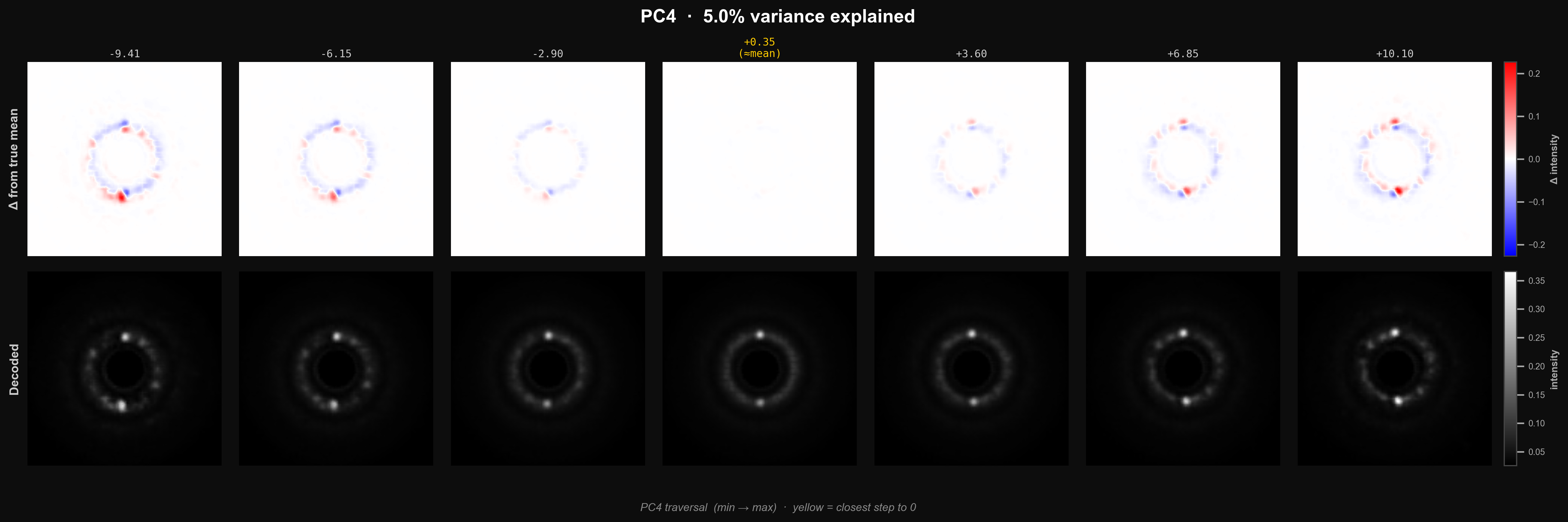}
\PCTraversalFigure{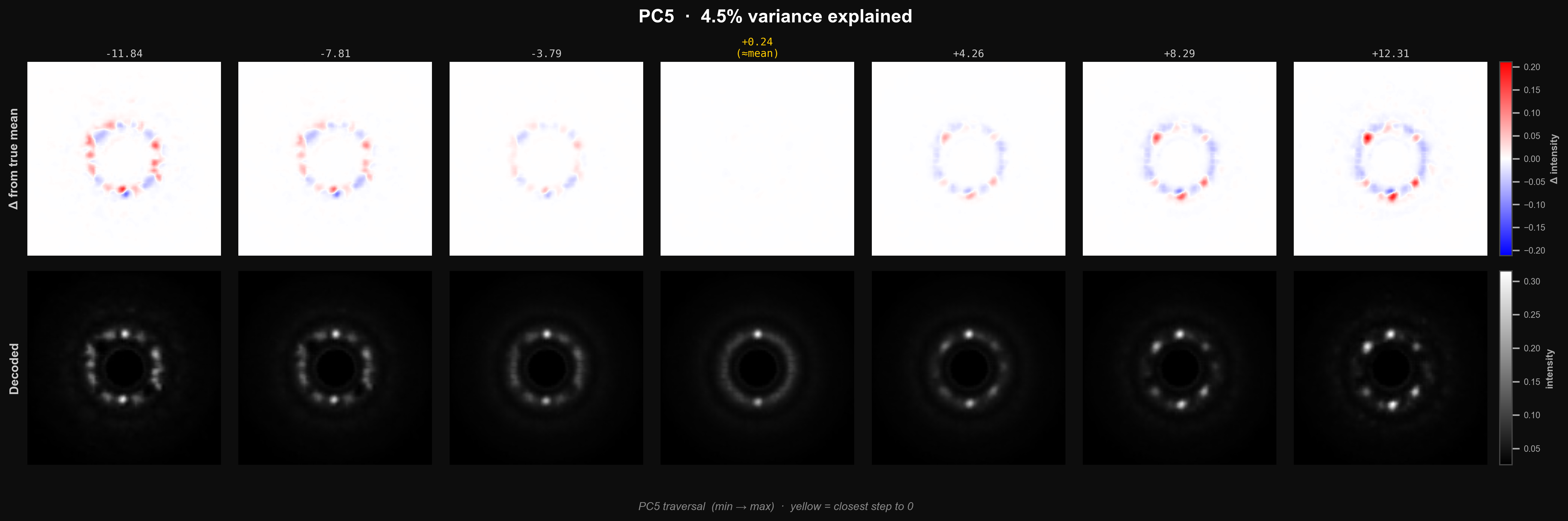}
\PCTraversalFigure{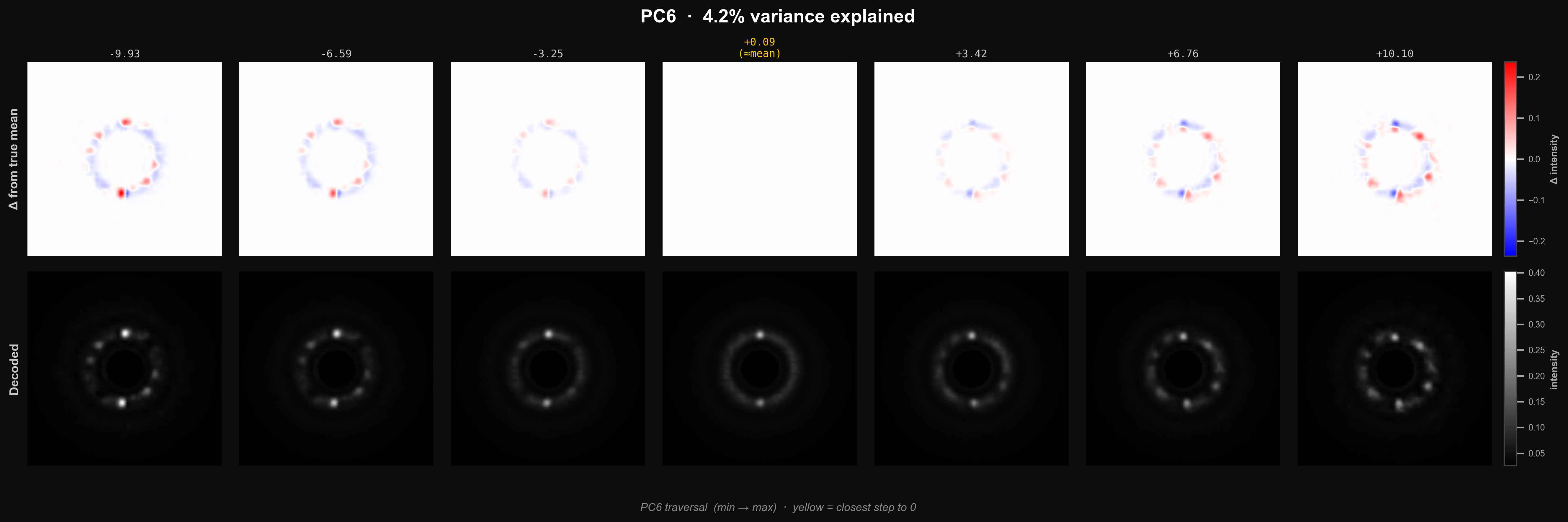}
\PCTraversalFigure{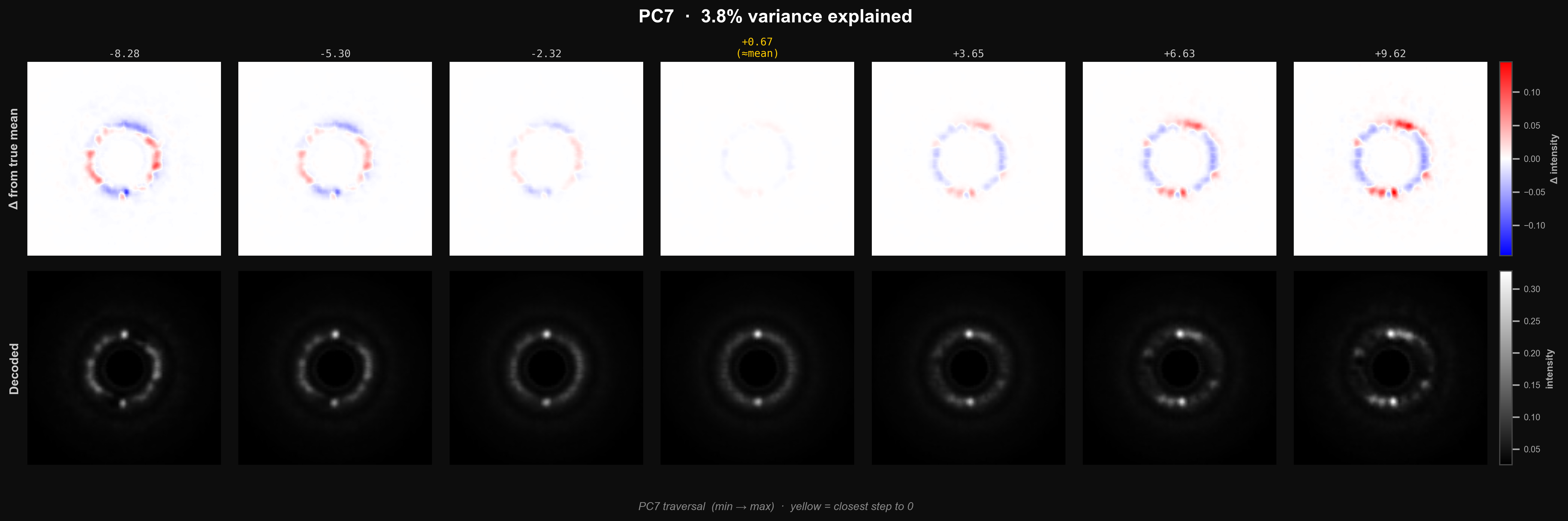}
\PCTraversalFigure{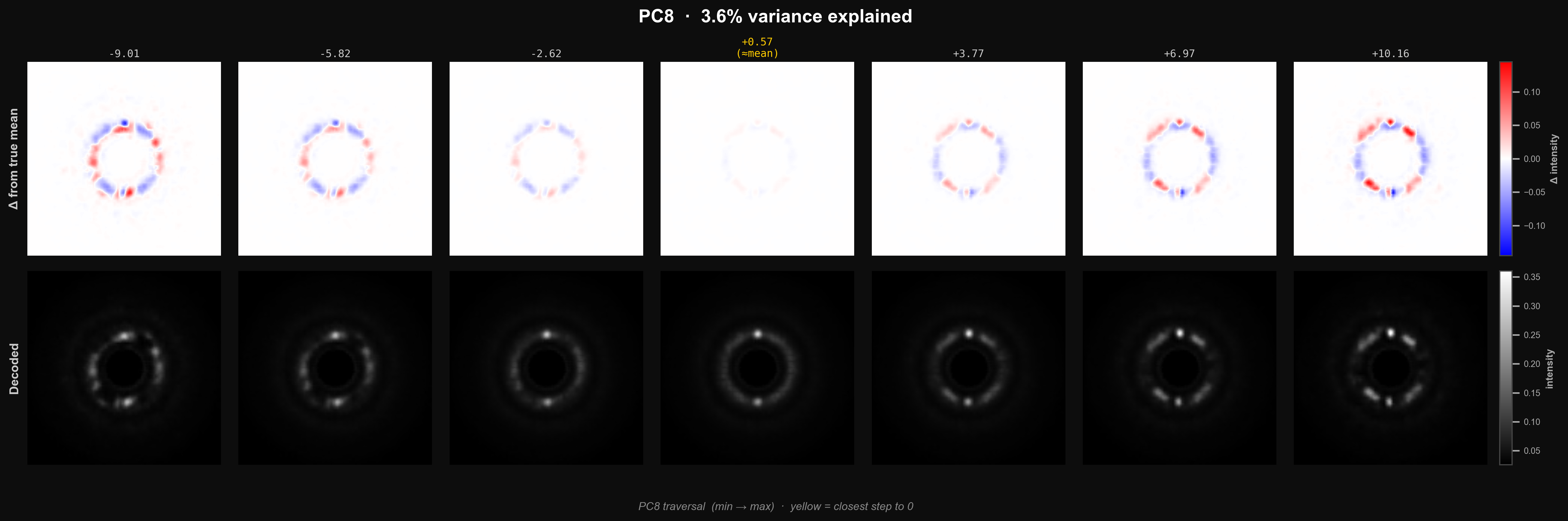}
\PCTraversalFigure{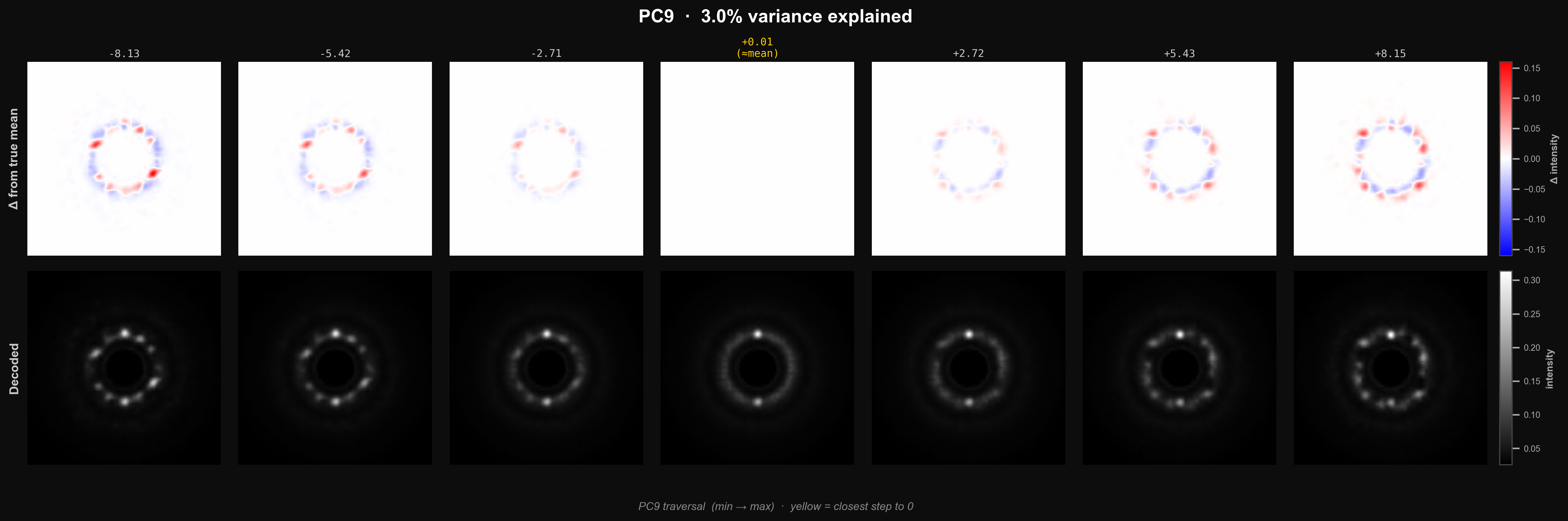}
\PCTraversalFigure{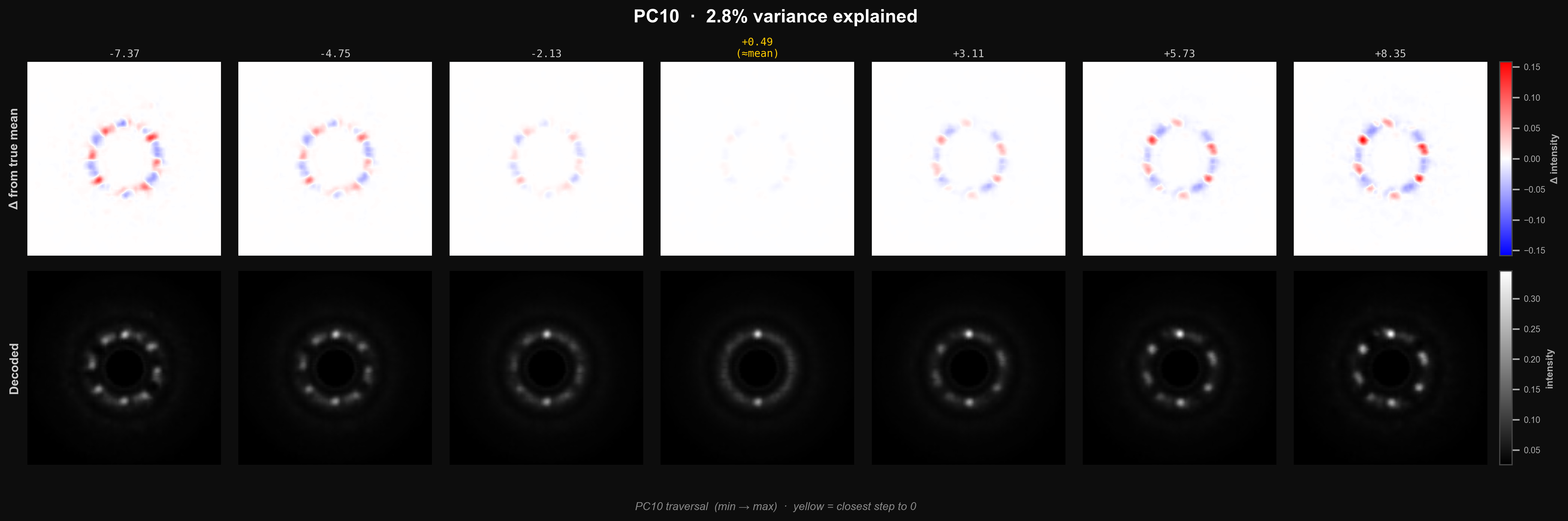}
\PCTraversalFigure{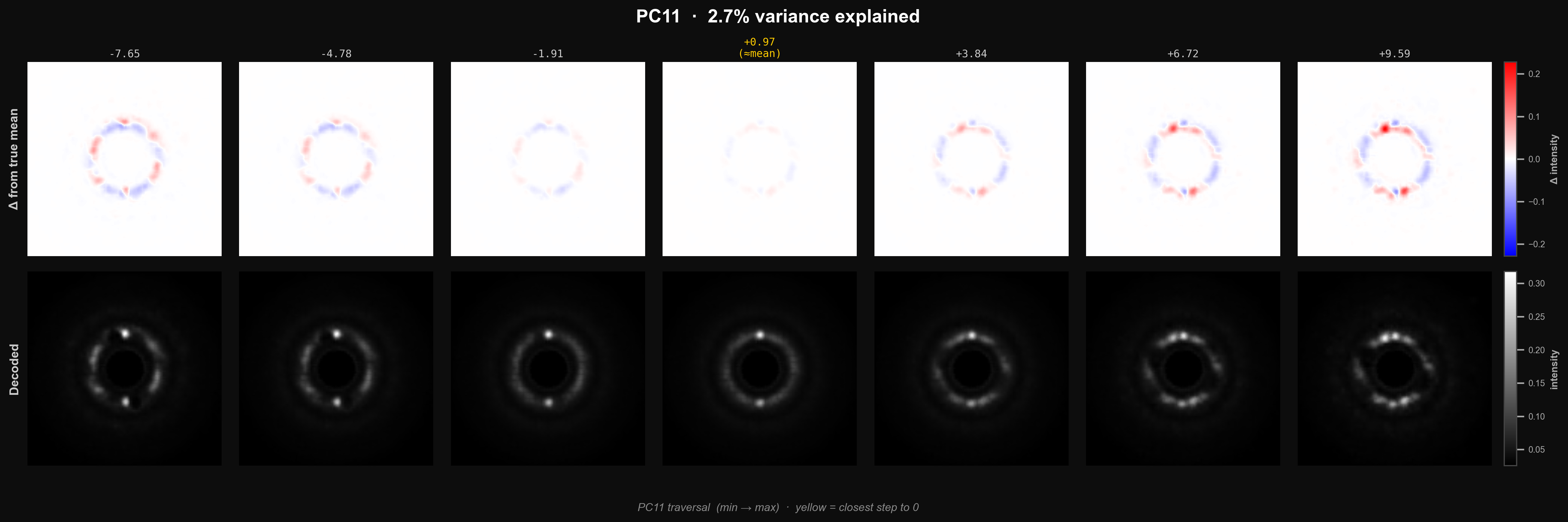}
\PCTraversalFigure{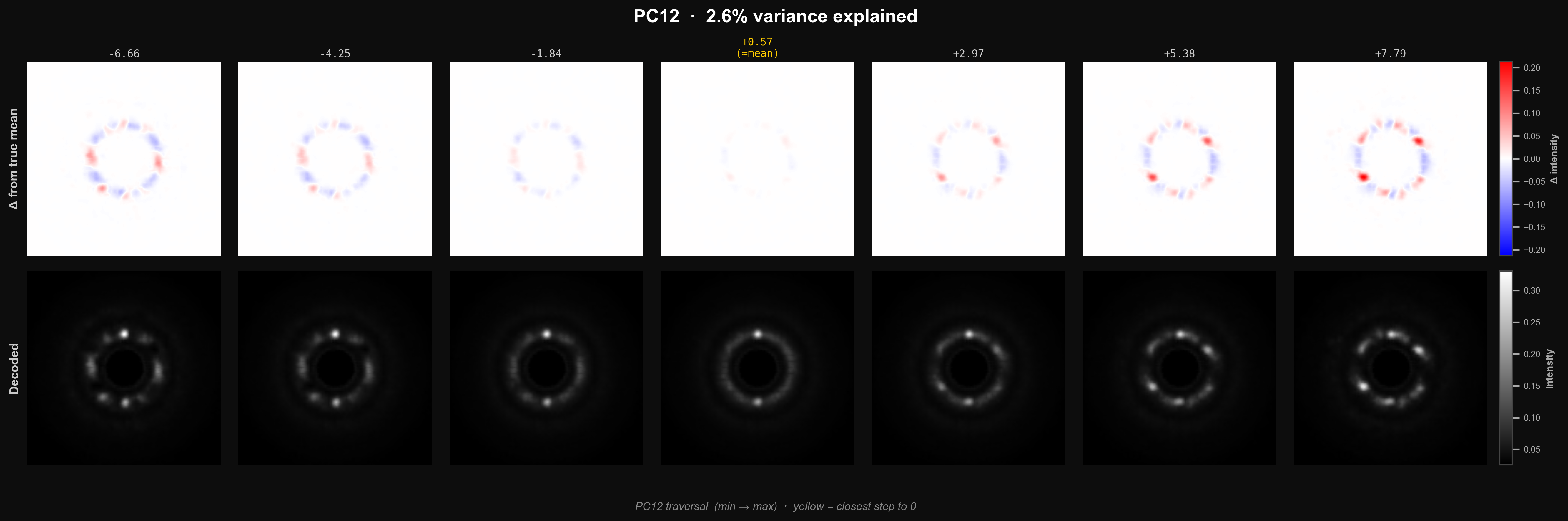}
\PCTraversalFigure{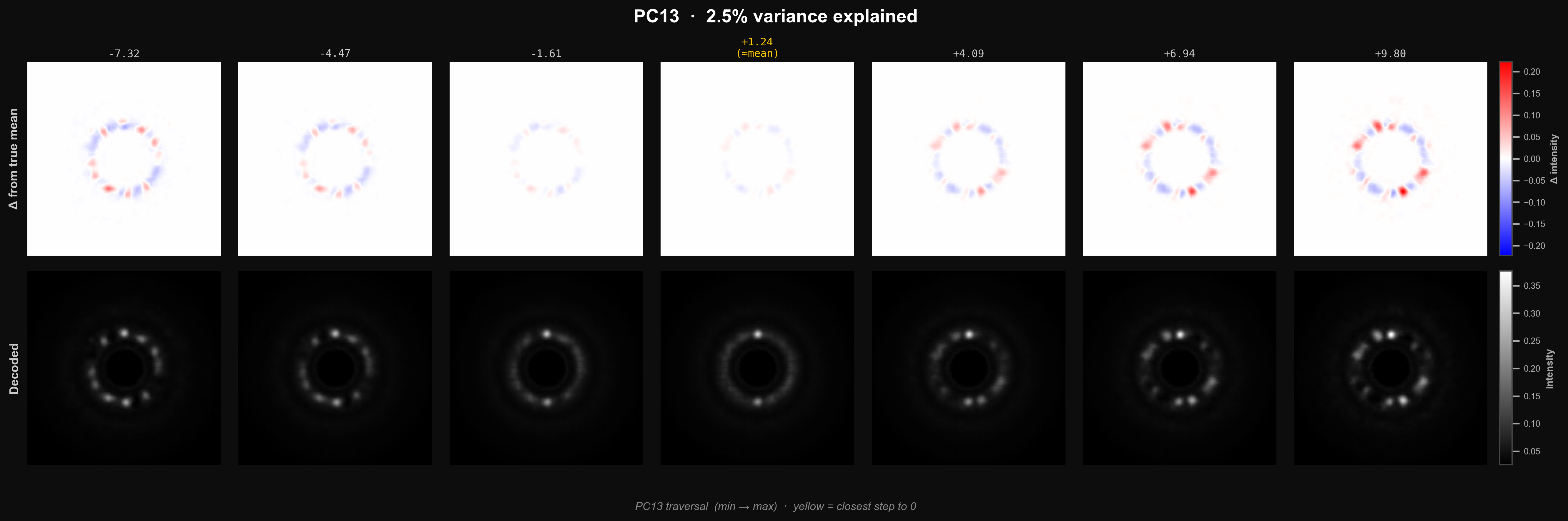}
\PCTraversalFigure{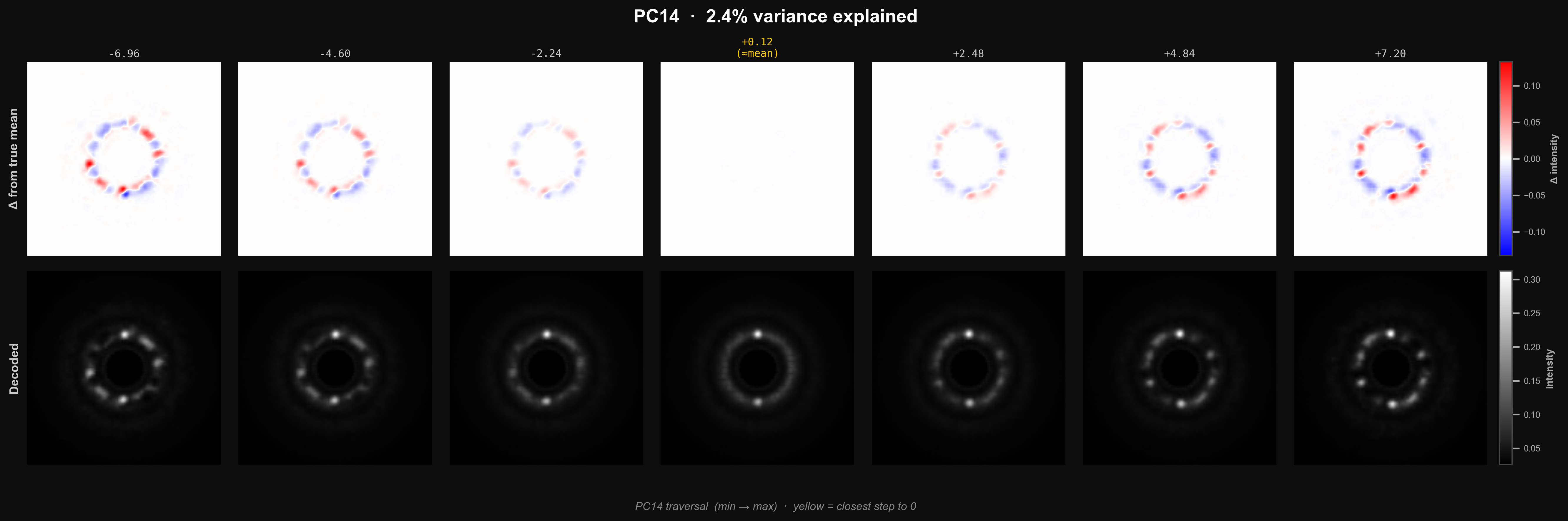}
\PCTraversalFigure{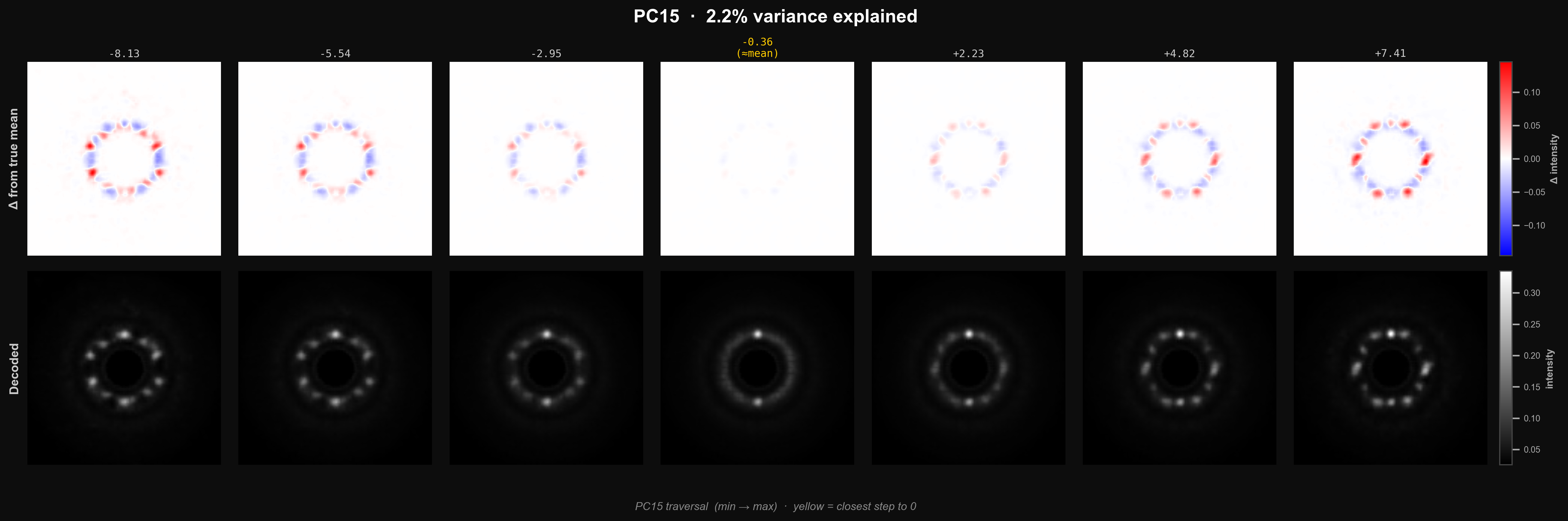}

\clearpage
% ============================================================
\section{Embedding experimental data in the simulation-trained latent space}

The present analysis aims to evaluate whether the simulation-trained VAE can encode and reconstruct previously unseen experimental nanodiffraction patterns. Specifically, we test whether a VAE trained \emph{exclusively} on simulated Cu--Zr nanodiffraction patterns can be used to draw meaningful insights from experimentally acquired datasets.  

% ------------------------------------------------------------
\subsection{Effect of preprocessing on latent-space alignment}

To account for differences between experimental and simulated diffraction images, we applied two different preprocessing and normalization procedures.  The first follows the protocol used for the simulations, except that rotational alignment is not applied and intensities are normalized by the global maximum of the experimental dataset. The second applies additional steps to the experimental image to remove noise and enhance high-intensity features of interest. Both procedures are detailed in Section~\ref{subsec:processing_partition}. We then evaluated the simulation-trained VAE on the experimental nanodiffraction dataset described in Section~2.3 of the main manuscript and assessed (i) how experimental patterns are embedded in the learned latent space and (ii) how faithfully the VAE reconstructs the experimental diffraction morphology.

\begin{figure}[!ht]
  \centering
  \includegraphics[width=0.98\linewidth]{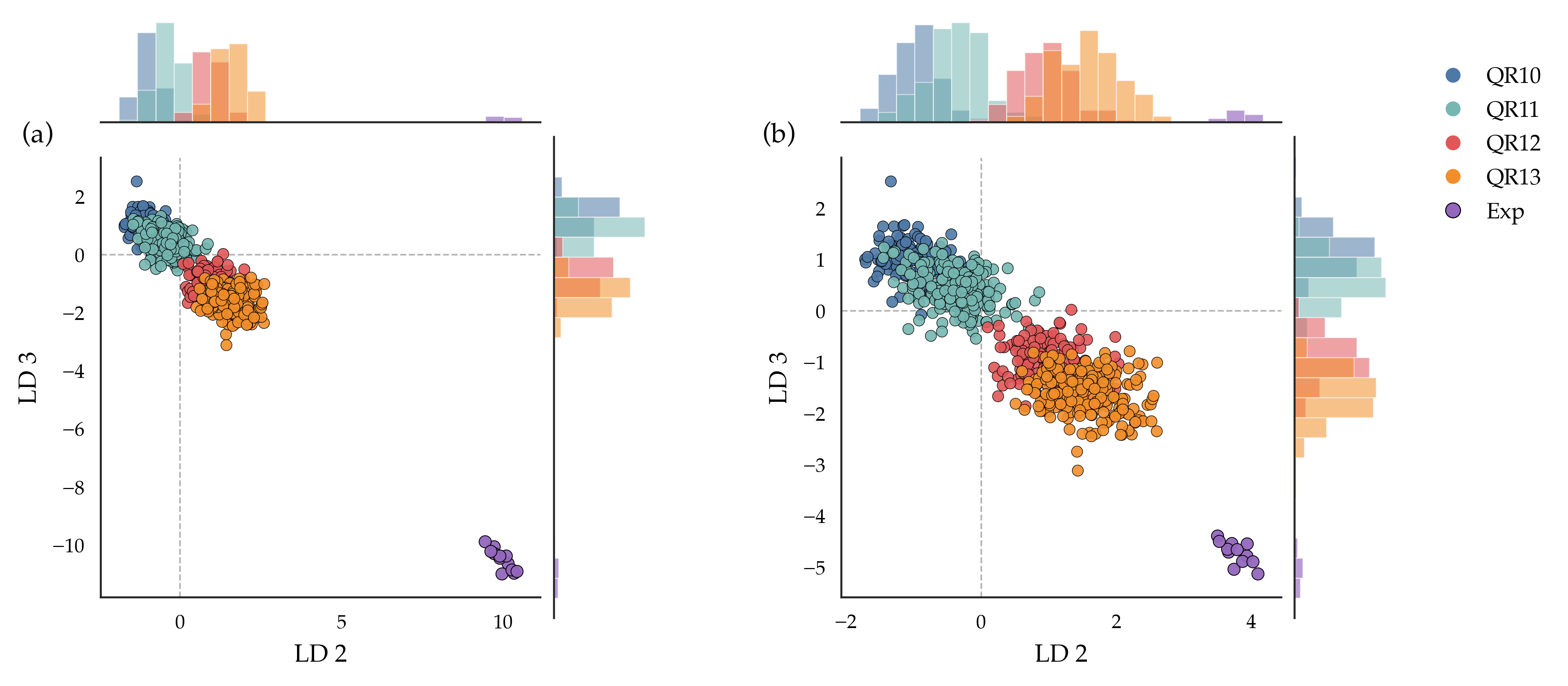}
  \caption{Latent-space embedding of simulated datasets (QR10--QR13) together with the experimental nanodiffraction dataset. (a) experimental data processed using the same preprocessing pipeline as the simulated images. (b) experimental data after mean subtraction, clipping negative values to zero, and renormalization.}
  \label{fig:exp_latent_preprocessing}
\end{figure}

Figure~\ref{fig:exp_latent_preprocessing} compares the latent-space embedding of the experimental nanodiffraction patterns under two preprocessing strategies, visualized using latent dimensions LD2 and LD3. In the left panel, where the experimental data are processed using the same preprocessing pipeline as the simulated images, the experimental patterns form a compact cluster that is clearly offset from the simulated datasets. This offset indicates that the simulation-trained encoder treats the experimental patterns as a coherent population while still placing them outside the simulated training distribution, consistent with a residual simulation-to-experiment domain gap of the kind reported for related VAE-based microscopy frameworks~\cite{vanhulst2026bridging}. In the right panel, the experimental patterns are mean-subtracted, negative values are clipped to zero, and the data are renormalized before being passed through the encoder. Under this modified preprocessing, the experimental embeddings shift noticeably closer to the simulated latent-space distribution; the marginal distributions along individual latent dimensions also move closer to those of the simulated data, indicating improved alignment at the level of selected latent coordinates. Overall, these results suggest that the simulation-trained latent space may provide a starting point for a common coordinate system for simulation and experiment, and that experimental-side preprocessing can improve cross-domain alignment.

% ------------------------------------------------------------
\subsection{Experimental reconstruction performance}

\begin{figure}[!ht]
  \centering
  \includegraphics[width=0.98\linewidth]{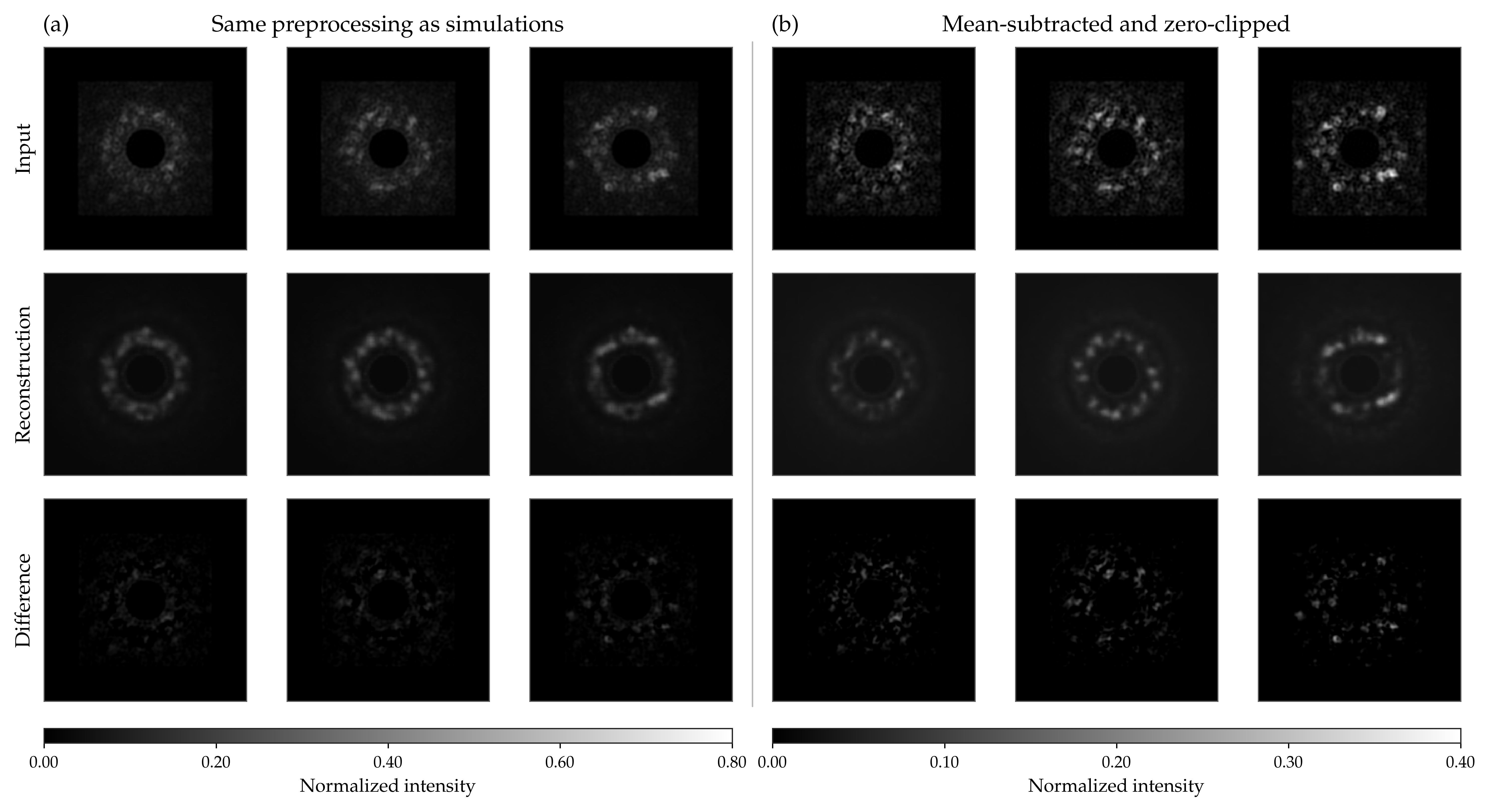}
  \caption{Experimental nanodiffraction image reconstruction from a simulation-trained VAE showing the effect of experimental preprocessing conditions on the reconstruction accuracy. (a) Original processed experimental image obtained using the same preprocessing as the simulated images (top), corresponding VAE reconstructions (middle), and absolute difference (bottom) resulting in relatively poor reconstructions. (b) Original processed experimental image obtained using the mean subtraction, zero clipping, and renormalization (top), corresponding VAE reconstructions (middle), and absolute difference (bottom) resulting in improved reconstructions.}
  \label{fig:exp_recon_comparison}
\end{figure}

Figure~\ref{fig:exp_recon_comparison} compares the VAE reconstructions of the experimental images with the original images under the two preprocessing procedures. Using max normalization after low-pass filtering alone, the simulation-trained VAE produces reconstructions that are visibly smoother and do not capture the sharpest experimental peak-like features well. Nevertheless, the encoder still places the experimental patterns into a coherent, well-defined region of latent space that is offset from the simulated datasets, as shown in Figure~\ref{fig:exp_latent_preprocessing}. The experimental diffraction patterns also exhibit a broader first diffuse ring than the simulated patterns. This difference is not fully captured by the VAE reconstructions, which is not unexpected given that the VAE was trained exclusively on simulated diffraction patterns. 
In contrast, when the mean subtraction with zero clipping protocol is applied, the reconstructed images more faithfully reproduce the dominant experimental intensity maxima on the diffuse ring, and the corresponding residual maps indicate that a larger fraction of salient diffraction contrast is captured. By reducing non-structural background intensity, a simulation-trained model can better capture the statistics of experimental diffraction patterns. 

To quantitatively assess reconstruction accuracy, we compute the mean squared error (MSE) between each preprocessed experimental diffraction pattern and its corresponding VAE reconstruction across all 1,200 images. The mean reconstruction MSE decreases from $(1.099\pm0.258)\times10^{-3}$ for the low-pass filtered images to $(0.870\pm0.158)\times10^{-3}$ following mean subtraction and zero-clipping, where the reported uncertainties represent one standard deviation across the images. This corresponds to a reduction of approximately 20.8\% in the mean reconstruction MSE. The reduction in both the mean and standard deviation indicates that the additional preprocessing yields lower and more consistent reconstruction errors. These reconstruction errors are evaluated relative to the respective preprocessed inputs and therefore do not directly quantify the preservation of information in the original experimental diffraction patterns.

Overall, these results show that a simulation-trained VAE can embed experimental nanodiffraction patterns into the same latent space used to organize simulated quench-rate datasets, while also highlighting that careful preprocessing of experimental images is essential for maximizing reconstruction fidelity. The improved experimental reconstructions obtained with mean subtraction and zero clipping strengthen the simulation--experiment bridge by ensuring that the peaks of the diffraction image, rather than instrument-dependent background intensity, are the focal point of the representation.

Although the simulation-trained latent representation is strongly associated with PE for the simulated glasses, this relationship cannot yet be reliably transferred to the experimental data. Notably, the predicted experimental PE lies above even that of the fastest simulated quench, opposite to the expected trend for an experimental specimen fabricated by directed laser deposition and subsequent remelting, with an estimated cooling rate far lower than QR10. This mischaracterization indicates that the experimental projection is dominated by the simulation--experiment domain gap. One possible explanation is the more prominent intensity peaks in the preprocessed experimental diffraction patterns, which may shift the latent representation along directions associated with PE in the simulated data. Differences in composition, specimen thickness, and acquisition conditions may further contribute to this shift.

\bibliographystyle{unsrt} 
\bibliography{references}